\documentclass{article}

\usepackage[margin=3.4cm]{geometry}

\usepackage[utf8]{inputenc}

\usepackage[dvipsnames]{xcolor}

\usepackage{graphicx} 
\usepackage{amsmath,amsfonts,amssymb, mathtools, amsthm,mathrsfs}
\usepackage{thm-restate}
\usepackage{multirow}
\usepackage{subcaption}
\usepackage{url}
\usepackage[normalem]{ulem}
\usepackage{tikz}
\usetikzlibrary{decorations.pathreplacing,arrows.meta,shapes.misc}
\usepackage{url}
\usepackage{algorithm}
\usepackage{algpseudocode}
\usepackage[algo2e,vlined,ruled,linesnumbered]{algorithm2e} 
\SetKwIF{If}{ElseIf}{Else}{if}{}{else if}{else}{end if}%
\SetKwFor{While}{while}{}{end while}%
\SetKwFor{For}{for}{}{end for}%
\DontPrintSemicolon
\usepackage{algorithm}

\usepackage{enumitem}

\usepackage{adjustbox}

\usepackage{tikz}
\usepackage{tikz-cd}
\usetikzlibrary{arrows}
\usetikzlibrary{arrows.meta}
\usetikzlibrary{patterns}
\usetikzlibrary{decorations.pathreplacing}
\usetikzlibrary{calc}

\usepackage[hidelinks]{hyperref} 
\usepackage[capitalize, nameinlink, noabbrev]{cleveref}

\theoremstyle{plain} 
\newtheorem{theorem}{Theorem}[section]
\newtheorem{lemma}[theorem]{Lemma}

\newtheorem{corollary}[theorem]{Corollary}
\theoremstyle{definition} 
\newtheorem{definition}[theorem]{Definition}
\newtheorem{observation}[theorem]{Obversation}
\newtheorem{remark}[theorem]{Remark}

\newtheorem{assumption}{Assumption}

\crefname{theorem}{Theorem}{Theorems}
\Crefname{theorem}{Theorem}{Theorems}
\crefname{lemma}{Lemma}{Lemmas}
\Crefname{lemma}{Lemma}{Lemmas}
\crefname{proposition}{Proposition}{Propositions}
\Crefname{proposition}{Proposition}{Propositions}
\crefname{corollary}{Corollary}{Corollaries}
\Crefname{corollary}{Corollary}{Corollaries}
\crefname{definition}{Definition}{Definitions}
\Crefname{definition}{Definition}{Definitions}
\crefname{remark}{Remark}{Remarks}
\Crefname{remark}{Remark}{Remarks}
\crefname{assumption}{Assumption}{Assumptions}
\Crefname{assumption}{Assumption}{Assumptions}
\crefname{observation}{Observation}{Observations}
\Crefname{observation}{Observation}{Observations}
\crefname{example}{Example}{Examples}
\Crefname{example}{Example}{Examples}

  

\usepackage{booktabs}

\newcommand\R{\mathbb{R}}

\usepackage{xspace}
\newcommand{\imp}{uncrowded\xspace}
\newcommand{\Imp}{Uncrowded\xspace}

\newcommand{\notimp}{crowded\xspace}

\newcommand{\velocech}{\texttt{velocech}\xspace}
\newcommand{\birthsimplices}{\texttt{birth\_simplices}\xspace}
\newcommand{\MuAlg}{\texttt{Mu}}
\newcommand{\Reduce}{\texttt{Reduce}}
\newcommand{\alphadual}{\texttt{alpha}$^*$\xspace}
\newcommand{\gudhia}{\texttt{GUDHI}$\alpha$\xspace}
\newcommand{\gudhic}{\texttt{GUDHI}\v{c}\xspace}

\DeclareMathOperator*{\Ch}{\check{{\mathrm{C}}}}

\DeclareMathOperator{\sse}{\subseteq}
\DeclareMathOperator{\gr}{grade}
\DeclareMathOperator{\dist}{dist}

\DeclareMathOperator{\upper}{upper}
\DeclareMathOperator{\low}{lower}

\newcommand{\define}[1]{{\bf \boldmath{#1}}}

\makeatletter
\renewcommand{\nllabel}[1]
{{\let\@currentlabel\algocf@currentlabel
		\let\@currentcounter\algocf@currentcounter
		\label{#1}}}%

\renewcommand{\algocf@nl@sethref}[1]{%
	\renewcommand{\theHAlgoLine}{\thealgocfproc.#1}%
	\hyper@refstepcounter{AlgoLine}%
	\gdef\algocf@currentlabel{#1}%
	\gdef\algocf@currentcounter{AlgoLine}%
}%
\makeatother

\usepackage{nicematrix}

\title{Velo\v{c}ech: Fast computation of \v{C}ech persistent homology in high dimension}

\author{H\aa vard Bakke Bjerkevik\thanks{SUNY at Albany, NY, USA}\and Barbara Giunti$^*$ \and Anna Schenfisch\thanks{KTH Royal Institute of Technology and Digital Futures, Stockholm, Sweden} \and Martina Scolamiero$^\dagger$}

\date{}

\begin{document}

\maketitle

\begin{abstract}
Computing the persistent homology of a Čech filtration is an infamously expensive task. 
A common
approach to this problem is to identify a subfiltration whose persistence approximates the true 
solution. 
Here, we instead take an exact approach and show that the Čech persistence barcode 
corresponds bijectively to a pairing of the set of simplices whose minimum enclosing balls have empty interiors, which we call uncrowded simplices. Identifying these simplices and using only them in the reduction, together with other optimization and geometrical tricks, provides a considerable speed-up in computation. 
We tested running time and memory usage against previous software, finding that as soon as the ambient dimension is greater than four, our method is more efficient on all fronts, usually by two orders of magnitude.
\end{abstract}

\section{Introduction}\label{sec_intro}
The \v{C}ech filtration of a pointset $P$ embedded in Euclidean space is a classic construction in topological data analysis used to understand the \emph{shape} of data \cite{Carlsson2009Topology,edelsbrunner2010computational}. By defining a~$k$-simplex on a subset of $(k+1)$-points whenever balls of radius $r$ centered at the points have a nonempty common intersection, for growing $r$, we obtain a filtration of simplicial complexes called the \v{C}ech filtration. Applying homology to this filtration, we then track how homology classes appear and disappear throughout the filtration in what is called a \emph{(persistence) barcode}.
By the persistent nerve theorem~\cite{bauer2203unified,borsuk1948imbedding}, this barcode coincides with the barcode of the homology of the union-of-balls filtration, which justifies our view that the barcode of a \v{C}ech filtration (\v{C}ech barcode, for short) captures shape characteristics of~$P$.

The \v{C}ech barcode can be computed by a standard column reduction of a \emph{boundary matrix}, encoding simplices in the filtration and their boundary relations \cite{standard_alg}. This is however costly in practice due to the large number of high-dimensional simplices that must be stored in classic reduction algorithms. Namely, on a pointset of size $n$, computing degree-$k$ homology requires reducing the $(k+1)$-boundary matrix, which contains $O(n^{k+1})$ columns (indexed by all $(k+1)$-dimensional simplices). As a result, \v{C}ech filtrations are not often used for persistence computations, despite their desirable properties given by the nerve theorem. In \cite[Theorem 3.9]{bauer2203unified} the authors prove that the $\alpha$ complex filtration \cite{EdelsbrunnerMucke1994} results in the same barcode as the \v{C}ech filtration, providing a practical solution in low ambient dimension where the computation of $\alpha$ complexes is cheap and gives rise to a much smaller boundary matrix than the \v{C}ech complex. In higher ambient dimensions, the $\alpha$ complex explodes in size, setting therefore a limit for computations, as in the case of the \v{C}ech complex. A common strategy in high dimensions has been to approximate \v{C}ech barcodes by using Vietoris-Rips (VR) filtrations. VR filtrations have the same size as the \v{C}ech complex but simplices can be enumerated more easily, leading to considerable speed up~\cite{bauer2021ripser}. 
Our article addresses the open question of how to efficiently and exactly compute \v{C}ech barcodes, particularly in high ambient dimensions (five or greater).
\medskip

\textbf{Our contributions} 
We develop a framework using \emph{uncrowded simplices} and \emph{alternating orders} as a basis for fast computation of \v{C}ech homology in high dimensions.
A key observation is that generically, whenever more than one simplex in the \v{C}ech filtration has the same minimal enclosing ball (which makes them crowded), none of those simplices contribute to the barcode.
We implement \velocech (from the Italian ``veloce''=fast), an algorithm for degree-one homology over $\mathbb{Z}_2$, and show it is faster than any current implementation in dimension $\geq 6$ (\cref{sec_experiments} and \cref{app_full_exp}).
At a high level, the strategy is to perform a standard column reduction of the boundary matrix of the \v{C}ech complex, but use a number of tricks to skip the vast majority of the columns that are reduced in a naive reduction.
Some of these optimizations do not directly depend on the idea of crowdedness, but crowdedness seems to play a central role in the overall efficiency.
Even though our theoretical framework depends on genericity, our implementation can handle non-generic input.

Because uncrowded simplices are examples of Gabriel simplices \cite{gabriel}, we use known
expected counts of Gabriel simplices to obtain upper bounds on the expected number of
bars in a \v{C}ech barcode; see \cref{upper_bound}. Omitted lemmas and
proofs are in \cref{app_lemmas}.
\medskip

\textbf{Related work} 
Broadly, the first algorithms to compute persistent homology in degree $k$ reduce a boundary matrix
indexed by all $k$ and $(k+1)$-dimensional simplices, computing both
the set of positive-length bars as well as zero-length bars,\footnote{Barcodes that specifically include zero-length bars are often referred to as \emph{verbose} or \emph{augmented}, and are theoretically interesting in their own right as well as useful in e.g., the setting of directional transforms.} 
resulting in a runtime of $O(n_k^2n_{k+1})$, where
$n_k$ and $n_{k+1}$ are the numbers of $k$- and $(k+1)$-simplices~\cite{standard_alg}. 
Although such a high runtime is attainable~\cite{bauer2024keeping,giunti_average,morozov2005persistence,cetin2026}, it is lower in expectation~\cite{giunti_average,giunti2025expected} and generally observed to take closer to linear time in practice, see, e.g.,~\cite{phat_paper,otter2017roadmap}.
Efficiency improvements to this original algorithm include innovations in reducing
the boundary matrix~\cite{bauer2024keeping,chen2011persistent,kapulkin2026redzed,koyama2023faster,pham2024computing}, parallelized or distributed methods
\cite{bauer2014clear,ceccaroni2024distributed,lewis2015parallel,torras2023distributing}, computing persistent cohomology
\cite{boissonnat2015compressed,de2011dualities, tausz2011research} (which is
often faster in practice), the development of an output sensitive algorithm
\cite{chen2011output}, or approximations, e.g., \cite{botnan2015approximating,buchet2014efficient,simBa,choudhary2017approximation,herick2024adaptive,kerber2013approximate}.
However, \v{C}ech filtrations in particular still suffer from size issues, and
many practitioners turn to other more computable filtrations (e.g., VR filtrations or $\alpha$ filtrations). 
A number of the ideas that we use have appeared in various forms in previous work.
Our algorithm is a variant of the standard barcode algorithm \cite{standard_alg}.
Our alternating orders are effectively a bookkeeping tool for zero-persistence apparent pairs, which are central to Ripser's efficiency \cite{bauer2021ripser,henselman2016matroid}.
We use exhaustive reduction \cite{Edel-Olsb,linkingnumbers,CZ05} and the compress principle of \cite{chen2011persistent}.
Our geometric criterion to detect when simplices do not contribute to the barcode is reminiscent of the techniques of \cite{koyama2026computationdegree1persistenthomology} to compute VR barcodes.
Probably the work most closely related to ours is RedZeD~\cite{kapulkin2026redzed} for VR barcodes, which also uses exhaustive reduction and compression along with a criterion for skipping entire cofacet loops that looks similar to ours.
However, because of the difference in the geometry of VR and \v{C}ech, the ways the approaches play out in practice are quite different.
VR has the advantage of a very structured grade function, and we rely heavily on geometry to be efficient without this advantage, whereas RedZeD takes a purely algebraic approach.

We compare with other methods computing \v{C}ech barcodes in \cref{sec_experiments}; our algorithm is always more time- and memory- efficient than~\cite{carlsson2024computing}, competitive with~\cite{maria2014gudhi} in dimensions four and five, and by far the fastest and most memory-efficient in dimension six and higher.

\section{Preliminaries}
\label[section]{sec_prelims}
In this section, we introduce several key definitions and lemmas. 
Throughout our paper, we fix a dimension $d\geq 1$ and a finite set $P\subset \R^d$.
\medskip

A \define{($k$-)simplex} is a nonempty subset $\sigma\sse P$ with $|\sigma|=k+1$.
If $\sigma\sse \tau$ are simplices, then~$\sigma$ is called a \define{face} of $\tau$ and $\tau$ a \define{coface} of $\sigma$. 
If $\sigma\sse \tau$ and $\dim(\sigma)=\dim(\tau)-1$, then $\sigma$ is more precisely a \define{facet} of $\tau$ and $\tau$ a \define{cofacet} of $\sigma$. 
A \define{simplicial complex} is a collection of simplices closed under face relation. 
A \define{filtration (or filtered simplicial complex}) is a nested sequence of simplicial complexes.
The \define{boundary} of a simplex is given by the collection of its facets. 
Given a total order on the simplices in a filtration, its \define{($k$-)boundary matrix} has as columns the ($k$-)simplices, as rows the ($(k-1)$-)simplices, and a non-zero entry in $(i,j)$ if and only if the simplex in row $i$ is a facet of the simplex in column $j$. 
Throughout the work, we assume a total order is given on the simplices, and blur the notation between the indices of rows and columns in a boundary matrix and their corresponding simplices. 
\medskip 

The focus of our work is \v{C}ech filtrations (named after~\cite{vcech1932theorie}). 
\v{C}ech filtrations form the \define{nerve} of a union of growing balls, to which they are homotopically equivalent \cite[Theorem 3.9]{bauer2203unified}, and hence retain all topological information of interest.
\medskip

For any finite set $\sigma\subset \R^d$, let $B(\sigma)$ be the minimal enclosing
ball (\define{MEB}) of $\sigma$. For technical convenience, we work with the following
definition of the Čech filtration; we show in \cref{lem_cech_def_equivalent}
that this is equivalent to the standard definition.

\begin{definition}[Čech filtration]\label[definition]{def_cech}
    Let $P \subset \R^d$ be finite. For $p \in P$, let $B_r(p)$ denote the closed ball with radius $r$ centered at $p$. 
    Then the \define{Čech complex at radius $r\geq 0$} is
    \begin{align*}
        {\Ch}_{r}(P) = \{\sigma \subseteq P \mid B(\sigma)\text{ has radius } \leq r\}.
    \end{align*}
    Because $P$ is finite, there is a discrete set of radii $0 = r_0 < r_1 < \ldots < r_m$ at which the Čech complex changes. Noting that whenever $r <
    r'$, we have ${\Ch}_r(P) \sse \Ch_{r'}(P)$, we then obtain a filtration of simplicial complexes we call the \define{Čech filtration of $P$}.
\end{definition}

Note that $\Ch_{r_0}(P)$ contains exactly all zero-simplices and that $\Ch_{r_m}(P)$ is the complete complex on $P$.
The radius of $B(\sigma)$ is the \define{grade of $\sigma$}, denoted $\gr(\sigma)$, and the set of $r$ such that $\sigma\in \Ch_{r}(P)$ is given by the interval $[\gr(\sigma), \infty)$.
\cref{lem_cech_def_equivalent} shows that our definition is equivalent to the one given in \cite[Sec
III]{edelsbrunner2010computational}. 
\medskip

We say that a total order $\sigma_1, \sigma_2, \ldots, \sigma_m$ over the simplices in a
filtration is \define{monotone} if 
$\sigma_j \nsubseteq \sigma_i$ for all~$i < j$, i.e., every simplex enters only after all its faces.
Furthermore, we say a total order is \define{compatible} with the \v{C}ech filtration if, in addition to being monotone, for all $i < j$, we have $\gr(\sigma_i) \leq \gr(\sigma_j)$. 
Note that iteratively including the simplices of a compatible total order itself defines a simplex-wise filtration (i.e., a filtration where at each step only one simplex enters), called a \define{compatible
simplex-wise filtration}. 
The so-called standard barcode algorithm \cite{standard_alg} performs a restricted Gaussian elimination on a boundary matrix to obtain the unique \define{pivot pair}: the \define{pivot} of a column is the row index (simplex) of its lowest non-zero element, and a matrix is \define{reduced} if all its non-zero columns have mutually distinct pivots. 
The pivot pairs are then given by the couples $(\mathrm{pivot\ of\ }j,j)$ (or $(i,\star)$ if column $i$ is reduced to zero and row $i$ is not a pivot of any reduced column), and the grades of the corresponding simplices give us a bar in the barcode of the underlying filtration (setting $\gr(\star)=\infty$). 
If these simplices have different grades, this bar has \define{positive length}.
However, the algorithm in \cite{standard_alg} is not the only reduction that would give us such pairs:

\begin{remark}\label[remark]{left_to_right_gives_barcode}
When the total order on the simplices is compatible with the \v{C}ech filtration, if the boundary matrix is reduced using only left-to-right column addition, the resulting pivot pairs give the correct barcode of the underlying \v{C}ech filtration.
This is a consequence of \cite[Corollary 1]{bauer2024keeping}, since left-to-right column additions do not alter the rank of the lower-left submatrices when the simplices are ordered according to a compatible order.
The full \v{C}ech complex is contractible, so there is exactly one bar that survives to infinity, and it is in degree $0$.
Thus, there is exactly one unpaired simplex, and it is a 0-simplex.
\end{remark}

Crucially, the persistence barcode for any type of filtration does not depend on the choice of compatible simplex-wise filtration; see \cite{giunti_decomposing_geometry}, \cite[Appendix B]{fasy2026faithful}.

\section{Uncrowded simplices and alternating orders}
\label[section]{sec_uncrowded}

In this section, we introduce two key definitions: \emph{uncrowded simplices} and \emph{alternating order}, and discuss their properties. To do so, we use the following genericity hypothesis. 

\begin{figure}[h]
    \centering
    \includegraphics{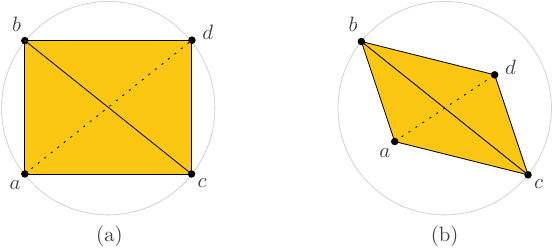}
    \caption{Pointsets that (a) do not and (b) do satisfy \cref{ass_generic}. }
    \label{fig:generic}
\end{figure}

\begin{assumption}
\label{ass_generic}
Let $S_B$ be the set of simplices that have $B\subset \R^d$ as their MEB.
Then there is some $\sigma \in S_B$ with $\sigma\sse \tau$ for all $\tau \in S_B$.
That is, any nonempty $S_B$ has a unique minimal element. Pointsets that do not/do satisfy the genericity assumption are shown in  \cref{fig:generic}.
\end{assumption}

\begin{definition}[\Imp simplex]
Let $P\subset \R^d$ be finite and consider $\sigma\subseteq P$. We say $\sigma$ is \define{\imp} if and only if it is the only subset of $P$ with $B(\sigma)$ as its MEB.
If $\sigma$ is not uncrowded, we call it \define{\notimp}.
We say that a crowded $\sigma$ is \define{self-crowded} if there is a proper subset $\tau\subsetneq \sigma$ with $B(\tau) = B(\sigma)$.
\end{definition}

\begin{figure}[h]
    \centering
    \includegraphics{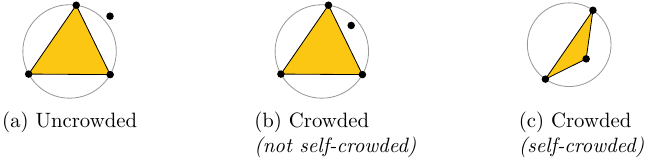}
    \caption{Three 2-simplices in yellow in $\R^2$ along with their
    MEBs. Figure (a) shows an uncrowded two-simplex, while (b)-(c) show crowded two-simplices. Figure (c) is specifically self-crowded.}
    \label{fig:uncrowded}
\end{figure}

See \cref{fig:uncrowded}. Note that the MEB of an uncrowded simplex $\sigma$ necessarily contains all vertices of $\sigma$ on its boundary.
Vertices are always \imp. 
Importantly, a simplex may be \imp even if its facets or cofacets are not, which means that the collection of \imp simplices does not generally form a simplicial complex.
\medskip

\begin{figure}[h]
    \centering
    \includegraphics{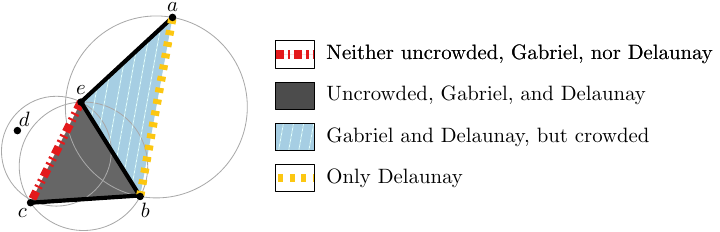}
    \caption{Selected simplices illustrating the differences between \imp,
    Gabriel, and Delaunay. 
   }
    \label{fig:comparison}
\end{figure}

\Imp simplices are reminiscent of {Gabriel} simplices and {Delaunay} simplices (named after work by Gabriel and Sokal~\cite{gabriel} and Delaunay~\cite{delaunay1934sphere}, respectively), but these notions are not equivalent (see \cref{fig:comparison} and Observation~\ref{lem_compare}).
A simplex~$\sigma$ is \define{Gabriel} if and only if the smallest ball with all vertices of
$\sigma$ in its boundary has an empty interior; $\sigma$ is \define{Delaunay}
if and only if there exists \emph{any} such ball with empty interior.

\begin{observation}
\label[obs]{lem_compare}
If a simplex is \imp, it is Gabriel. If it is Gabriel, it is Delaunay.
All Gabriel edges are also \imp, and all Delaunay $k$-simplices in $\R^{k}$ are also Gabriel.
\end{observation}

\begin{figure}[h]
    \centering
    \includegraphics{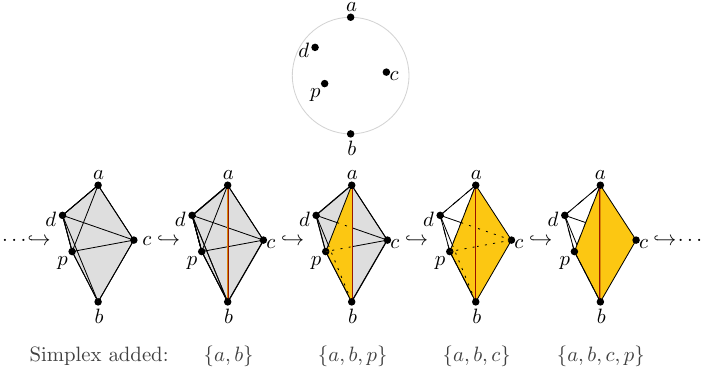}
    \caption{A portion of an alternating order of simplices of $P =\{a,b,c,d,p\}$ along with its associated simplex-wise filtration (bottom). We have $\mu(\sigma) = p$ for all simplices $\sigma$ of $P$ that contain both~$a$ and $b$, i.e., all those that have the MEB shown in grey, and hence also the same grade.}
    \label{fig:p_alternating}
\end{figure}

Uncrowded simplices are of interest because they are the only ones giving rise to positive-length bars, i.e., contributing to homology. 
To prove this claim (\cref{lem_uncrowded_selfcrowded}) and efficiently pair crowded simplices so that their reduction can be skipped, we use the following definition (see \cref{fig:p_alternating}), which can be computed explicitly by combining \cref{algo_mu} and \cref{lem_alternating_order_exists}.

\begin{definition}[Alternating order]
\label[definition]{def:alternating}
Let $P \subset \R^d$ be a pointset.
For any ball $B \subset \R^d$, let~$S_B$ be the set of simplices of $P$ with $B$ as their MEB.
A total order $\preceq$ on the simplices of $P$ is \define{alternating} if; (i)
it corresponds to a simplex-wise filtration compatible with the \v{C}ech
filtration, (ii) if $\sigma \preceq \sigma' \preceq \sigma''$ and $\sigma,
\sigma''\in S_B$, then $\sigma' \in S_B$, and (iii)
For some $p$ not contained in any $\sigma_i \in S_B$ with $|S_B|\geq 2$ 
the restriction of the order to $S_B$ is of the form
\[
\sigma_1, \sigma_1\cup \{p\}, \sigma_2, \sigma_2\cup \{p\}, \dots, \sigma_k, \sigma_k\cup \{p\} \, .
\]
\end{definition}

Conceptually, an alternating order (i) respects the partial orders of face/coface relations (i.e., is monotone) and of grade, and (ii) groups simplices with the same MEB together. The point $p$ in (iii) is a choice of point making the simplices of $S_B$ crowded, and allows us to order simplices with the same grade in the same MEB.

\begin{restatable}{lemma}{alternatingorder}
\label[lemma]{lem_alternating_order_exists}
Suppose $P\subset \R^d$ satisfies \cref{ass_generic}.
Then the set $\Sigma$ of simplices of $P$ has an alternating order.
For every ball $B$ with $S_B\neq \emptyset$, let $\sigma_B$ be the unique minimal simplex in $S_B$ guaranteed by \cref{ass_generic}.
More specifically, any choice of a monotone total order on $\Sigma$, a total order on balls (both denoted by $<$), and a point $p_B \in (P\cap B) \setminus \sigma_B$ for every $B$ with $|S_B|\geq 2$ determines an alternating order $\preceq$ as follows: For $\sigma\neq \sigma'$, we have $\sigma \prec \sigma'$ if
\begin{enumerate}
\item\label{alt_ord_1} $\gr(\sigma)<\gr(\sigma')$, or 
\item\label{alt_ord_2} $\gr(\sigma)=\gr(\sigma')$ and $B(\sigma)<B(\sigma')$, or
\item\label{alt_ord_3} $B(\sigma)=B(\sigma') \eqqcolon B$ and $\sigma\setminus \{p_B\} < \sigma'\setminus \{p_B\}$ or $\sigma\cup \{p_B\} = \sigma'$.
\end{enumerate}
\end{restatable}

The proof of this lemma is presented in \cref{app_lemmas}.

\begin{figure}
    \centering
    \includegraphics{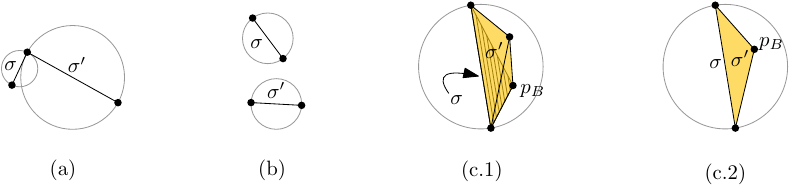}
    \caption{In each of (a)-(c), we see an example of $\sigma\prec\sigma'$
    corresponding to
    \crefrange{alt_ord_1}{alt_ord_3} of \cref{lem_alternating_order_exists},
    respectively. The first and second cases of \cref{alt_ord_3} are shown in (c.1) and (c.2), respectively.}
    \label{fig:placeholder}
\end{figure}

To avoid reducing the columns of crowded simplices, we define the following function $\mu$, which allows us (\cref{lem_good_pairing_from_alternating_order}) to pair crowded simplices efficiently.
See \cref{fig:p_alternating}.

\begin{definition}[$\mu_\preceq$]
\label{def_mu}
Let $\Sigma$ be the set of simplices of $P$, and let $\preceq$ be an alternating order on $\Sigma$.
For any ball $B$ with $|S_B| \geq 2$, let $p_B$ be the point $p$ described in \cref{def:alternating} (iii).
For any other $B$, let $p_B = -1$.
Then $\preceq$ induces a function $\mu_\preceq\colon \Sigma\to P\cup \{\star\}$ by $\mu(\sigma) = p_{B(\sigma)}$.
\end{definition}

For sets $A$ and $B$, let $A\Delta B = (A\cup B) \setminus (A\cap B)$ be their symmetric difference.
\begin{lemma}
\label[lemma]{lem_good_pairing_from_alternating_order}
Let $\preceq$ be an alternating order on the simplices of $P$ and let $\mu=\mu_\preceq$.
Then, for every crowded simplex $\sigma\sse P$,
$\sigma$ and $\sigma \Delta \{\mu(\sigma)\}$ (i) have the same grade, (ii) are consecutive in $\preceq$, and (iii) are paired together via the pairing induced by $\preceq$.
\end{lemma}

\begin{proof}
Let $\tau$ and $\tau'=\tau\cup \{p\}$ be the simplices $\sigma$ and $\sigma \Delta \{p\}$.
(Which is which depends on whether $p\in \sigma$).
Let $B=B(\sigma)$.
Because $\sigma$ is crowded, it is not the only simplex in $S_B$. Then by \cref{lem_alternating_order_exists}, $\sigma \Delta \{p\}\in S_B$, and $\tau$ appears immediately before $\tau'$ in the order of~$\preceq$, showing (i) and (ii).
Moreover, (ii) implies that $\tau$ is the latest proper face of $\tau'$ and $\tau'$ is the earliest proper coface of $\tau$. Then $(\tau, \tau')$ is an \emph{apparent pair}, and 
by \cite[Lemma 3.3]{bauer2021ripser}, (iii) follows. 
\end{proof}

\begin{lemma}
\label[lemma]{lem_uncrowded_selfcrowded}
Let $\sigma$ be a $k$-simplex for some $k\geq 0$. Then,
\begin{itemize}
\item[(a)] $\sigma$ is uncrowded if and only if $\sigma$ is paired with a simplex of a different grade or $\sigma$ is the unique unpaired zero-simplex, and
\item[(b)] if there is another $k$-simplex with the same MEB as $\sigma$, then
$\sigma$ is self-crowded.
\end{itemize}
\end{lemma}

\begin{proof}
\textit{(a)} ($\Leftarrow$) By \cref{lem_good_pairing_from_alternating_order}(i),(iii), if $\sigma$ is crowded, then it is paired with a crowded simplex of the same grade, which shows the claim by contraposition. 
$(\Rightarrow)$ 
As every crowded simplex is paired with a crowded simplex, it follows that every uncrowded simplex is either paired with an uncrowded simplex or it is the unique unpaired zero-simplex. (See \cref{left_to_right_gives_barcode}.)
Let~$(\sigma,\tau)$ be an uncrowded-uncrowded pair.
All the cofacets of $\sigma$ have larger grade than~$\sigma$: they cannot have the same minimal enclosing ball by uncrowdedness, and they cannot have a different MEB with the same or smaller radius by uniqueness of MEB.
Thus, all the columns in the boundary matrix where the row of $\sigma$ is nonzero have grade larger than $\gr(\sigma)$.
This stays true through any sequence of left-to-right column additions, so $\tau$, the label of the column for which $\sigma$ is the pivot after a complete column reduction, has a larger grade than $\sigma$.

\textit{(b)} We show the contrapositive.
Let $\sigma'\sse \sigma$ be the unique minimal element of $S_{B(\sigma)}$ guaranteed by \cref{ass_generic}.
Assuming $\sigma$ is not self-crowded, we get $\sigma=\sigma'$.
But then all the other simplices in $S_{B(\sigma)}$ have higher dimension than $\sigma$ by minimality of $\sigma$.
In other words, there is no other $k$-simplex with the same minimal enclosing ball as $\sigma$.
\end{proof}

\section{The Velo\v{c}ech algorithm}
\label{sec_algorithm}

In this section, we present our main contribution: Velo\v{c}ech, an efficient algorithm to compute the persistent homology of \v{C}ech filtrations (\cref{algo_k_homology}). 
\medskip 

Our algorithm works in increasing degrees, meaning that when we compute homology in degree $k$, degree $k-1$ has already been computed. 
In particular, we know which $k$-simplices are already paired with a $(k-1)$-simplex and can be skipped. 
With the exception of the columns introduced on \cref{line_alg_velocech_sigma00} of \cref{algo_k_homology}, the column data structure used in the algorithms is of the form $C=(C$.col$, C$.grade$, C$.index$)$, where $C$.col is the column itself, $C$.grade is the grade of the column, and $C$.index is the simplex label of the column.
Apart from one ``active column'' $C$, we always store columns as $\sigma$.column where $\sigma$ is the pivot of the column.
We use $\star$ as a default uninitialized value for any type.
We begin with two auxiliary functions, \MuAlg$_k$ (\cref{algo_mu}) and \Reduce\xspace{} (\cref{algo_reduce}).

\begin{algorithm2e}[h!]
\LinesNumbered
\caption{\MuAlg$_k(P)$: $\mu(\sigma)=p_{B(\sigma)}$ as in \cref{lem_alternating_order_exists} whenever $|S_{B(\sigma)}|\geq 2$.}
\label{algo_mu}
\For{simplex $\sigma$ of $P$ by increasing dimension $\leq k$}{
\If{$\sigma$ is the minimal simplex in $S_{B(\sigma)}$}{
Pick a $p\in (P\cap B(\sigma))\setminus \sigma$ if it exists and set $\mu(\sigma) = p$}
\Else{
$\sigma'$ = the minimal simplex in $S_{B(\sigma)}$\;
$\mu(\sigma)$ = $\mu(\sigma')$ \Comment{Ensures $p_{B(\sigma)}=p_{B(\sigma')}$ when $B(\sigma)=B(\sigma')$}
}
}
\end{algorithm2e}

Under \cref{ass_generic}, given a monotone total order on $\Sigma$ and on the set of MEBs, and a choice of $\mu\colon \Sigma \to P\cup \{\star\}$, \cref{lem_alternating_order_exists} describes an alternating order~$\preceq$ and a recipe for checking if $\sigma\preceq \sigma'$, namely checking the bullet points in the lemma in order.
We use this recipe in \cref{line_reduce_prec} of \cref{algo_reduce} and \cref{line_alg_velocech_sort} of \cref{algo_k_homology}.
\Reduce($C$) is only called if $C$.index is not self-crowded because of \cref{line_alg_velocech_if_selfcrowded_continue} in \cref{algo_k_homology}.
By \cref{lem_uncrowded_selfcrowded}~(ii), to check $\sigma$.column $\succ C$ on \cref{line_reduce_prec}, we therefore only need to check the first two bullet points of \cref{lem_alternating_order_exists} using the grade and index, avoiding the potentially costly computation of~$p_{B(\sigma)}$.
On \cref{line_reduce_prec}, we sometimes treat grades of the form $g^+$, which we read as an element with~$g<g^+<g'$ for all real numbers $g'>g$ when evaluating $\sigma$.column $\succ C$.

\begin{algorithm2e}[h]
\caption{\Reduce($C$)}
\label{algo_reduce}
\While{$C$.col nonzero}{
$\sigma$ = the pivot of $C$\;
\If{$\sigma$.column = $\star$ or $\sigma$.column $\succ C$\Comment{Checks conditions \ref{alt_ord_1},\ref{alt_ord_2} in \cref{lem_alternating_order_exists}}\nllabel{line_reduce_prec}}{
return
}
$C$.col = $C$.col$+\sigma$.column.col
}
\end{algorithm2e}

To make sure that we are not changing $\preceq$, we keep $\mu(\sigma)$ in the memory for every $\sigma$ for which we have computed it, and use the same order of simplices and balls used in \cref{lem_alternating_order_exists}.

\begin{algorithm2e}[h]
\caption{Velo\v{c}ech$_k$: Computing $H_k(\Ch(P))$ for $k\geq 0$ from input $P$}
\label{algo_k_homology}
Run \MuAlg$_k(P)$\nllabel{line_velocech_callMu}\;
sort the $k$-simplices by $\preceq$; if $k\geq 1$, run Velo\v{c}ech$_{k\text{-}1}(P)$ from \cref{line_alg_velocech_sort} \nllabel{line_alg_velocech_sort}\;
\birthsimplices = empty list\;
\For{every $k$-simplex $\sigma$}{
\If{$\sigma$ is paired with a $(k$-$1)$-simplex\Comment{Checks if $\sigma$ was paired via Velo\v{c}ech$_{k\text{-}1}(P)$}\nllabel{line_alg_velocech_sigma00_if}}{
$\sigma$.column = $(\{\sigma\}, 0, 0)$\nllabel{line_alg_velocech_sigma00}}
\ElseIf{$\mu(\sigma)\neq \star$ \Comment{I.e., $\sigma$ is crowded}\nllabel{line_alg_velocech_sigma_crowded_if}}{
$\sigma$.column = $(\partial(\sigma\cup \{\mu(\sigma)\}), \gr(\sigma), \sigma\cup \{\mu(\sigma)\})$\nllabel{line_alg_velocech_sigma_crowded}}
\Else{\birthsimplices.append($\sigma$) \Comment{$\sigma$.column stays uninitialized}}
}
\For{every $k$-simplex $\rho$}{
\lIf{\Reduce$(\{\rho\}, \gr(\rho)^+, \star)$.col = $0$}{continue \nllabel{line_alg_velocech_if_reduce_continue}}
 pick an $a\in\sigma$\;
\For{every cofacet $\tau = \rho\cup \{c\}$ of $\rho$ by increasing $\dist(a,c)$\nllabel{line_velocech_for_cofacet}}{
\lIf{$\tau$ is self-crowded}{continue\nllabel{line_alg_velocech_if_selfcrowded_continue}}
\lIf{\Reduce$(\{\rho\}, \dist(a,c)^+, \star)$.col = $0$}{break\nllabel{line_alg_velocech_if_reduce_break}}
$C = (\partial(\tau),\gr(\tau), \tau)$\nllabel{line_velocech_C_partial_grade_tau}\;
\Reduce($C$)\nllabel{line_alg_velocech_reduceC}\; 
\While{$C$.col nonzero}{
$\sigma$ = the pivot of $C$\nllabel{line_velocech_sigma_pivotC}\;
swap $\sigma$.column and $C$\nllabel{line_velocech_swap}\nllabel{line_alg_velocech_swap}\;
\lIf{$C == \star$}{break\Comment{case I: $\sigma$.column not initialized before \cref{line_alg_velocech_swap}}\nllabel{line_velocech_Cstar_break}}
\Reduce($C$) \Comment{case II: $\gr(\sigma\text{.column})>\gr(C)$ before \cref{line_alg_velocech_swap}}\nllabel{line_alg_velocech_reduceC_graded}
} 
}
}
\For{$\sigma$ in \birthsimplices\nllabel{line_velocech_for_birthsimplices}}{
output $(\sigma,\sigma$.column.index$)$ \nllabel{line_velocech_output_birthsimplices}
}
\end{algorithm2e}

\begin{theorem}
If $P$ satisfies \cref{ass_generic}, then \cref{algo_k_homology} outputs exactly the pairs in the barcode pairing of $\preceq$ giving rise to bars of positive length.
\end{theorem}

\begin{proof}
Fix an alternating order $\preceq$ on the simplices of $P$.
(In practice, this is computed using \cref{lem_alternating_order_exists} with the $\mu$ values chosen in \cref{algo_mu}.)
For technical convenience, we add an element $0$ to this order before every other element, used on \cref{line_alg_velocech_sigma00}.
A ``left-to-right'' column addition means adding a column $C$ to a column $C'$ where $C$.index $\prec$ $C'$.index.

For every $k$-simplex $\sigma$ paired with a $(k-1)$-simplex, \cref{line_alg_velocech_sigma00_if,line_alg_velocech_sigma00} store a column $\sigma$.column that has a single nonzero entry in position $\sigma$.
We view these as columns that are not part of the boundary matrix, but are to the left of every column in the boundary matrix, and allow us to zero out the $\sigma$-entry of any column when running \Reduce$(C)$.
By the compress principle of \cite{chen2011persistent}, zeroing out these rows does not change the set of pivots.
Except for those introduced on \cref{line_alg_velocech_sigma00}, every $\sigma$.column appearing at any point in the algorithm stores a column of the boundary matrix with pivot $\sigma$, possibly after some other boundary columns have been added to it.
\cref{line_alg_velocech_sigma_crowded} stores a selected set of boundary columns $\sigma$.column.
Each such $\sigma$.column has $\sigma$ as its pivot, because by \cref{lem_good_pairing_from_alternating_order}, $\sigma$ is ordered immediately before $\sigma\cup \{\mu(\sigma)\}$.
At every point in the algorithm, we make sure that every $\sigma$.column has $\sigma$ as its pivot; it follows that no two columns of the form $\sigma$.column can have the same pivot.

Suppose \Reduce$(C)$ reduces a column by left-to-right additions until $C$ does not share a pivot with any column to its left.
(\cref{algo_reduce} does not explicitly guarantee only left-to-right additions when two columns have the same grade, but we will discuss this later.)
Then if \cref{line_alg_velocech_if_reduce_continue,line_alg_velocech_if_selfcrowded_continue,line_alg_velocech_if_reduce_break} are deleted, the algorithm performs a variant of a standard left-to-right column reduction of the $(k+1)$-boundary matrix:
the for loops iterate through every $(k+1)$-simplex $\tau$, introduce the boundary column of $\tau$ on \cref{line_velocech_C_partial_grade_tau}, and perform a reduction on 
\crefrange{line_alg_velocech_reduceC}{line_alg_velocech_reduceC_graded}.
Whenever we find a new pivot, we store the new column as $\sigma$.column on \cref{line_velocech_sigma_pivotC}, where $\sigma$ is the pivot, and move on to the next iteration on \cref{line_velocech_Cstar_break}.
Since we are not iterating through the $(k+1)$-simplices in order by grade, we may reduce a column $C$ until it has the same pivot as a column $C'$ to the right of it.
\cref{line_velocech_swap} takes care of this by storing $C$ and starting to reduce $C'$ instead.
Each $(k+1)$-simplex is enumerated once for each of its facets, which is equivalent to having $k+2$ copies of every column in the boundary matrix (totally ordered by $\preceq$).
This simply means that all but the first copy of the column will reduce to zero because they are in the span of the previous columns.
At the end, we have stored all nonzero columns of the reduced boundary matrix as $\sigma$.column, where $\sigma$ is the pivot of the column and $\sigma$.column.index is the pivot partner of $\sigma$.
On \cref{line_velocech_for_birthsimplices,line_velocech_output_birthsimplices}, we output the pivot pair $(\sigma, \tau)$ if and only if $\sigma$ is uncrowded and not paired with a $(k-1)$-simplex.
By \cref{lem_uncrowded_selfcrowded} (i), these are exactly the pivot pairs for which the paired simplices have different grades, which are exactly those giving rise to positive-length intervals.

Now let us consider the full algorithm with \cref{line_alg_velocech_if_reduce_continue,line_alg_velocech_if_selfcrowded_continue,line_alg_velocech_if_reduce_break} and \cref{algo_reduce} included.
To show that the matrix reduction is correct, it is enough to show that 
\cref{line_alg_velocech_if_reduce_continue,line_alg_velocech_if_selfcrowded_continue,line_alg_velocech_if_reduce_break} cause us to skip all iterations of $\tau$ only if $\tau$'s boundary column either reduces to zero or was introduced on \cref{line_alg_velocech_sigma_crowded}.

A crowded simplex $\tau$ is always ok to skip:
Either it is paired with a $(k+2)$-simplex, in which case its column can be reduced to zero by a left-to-right column reduction \cite{chen2011persistent}, or it is paired with a $k$-simplex of the same grade (due to \cref{lem_good_pairing_from_alternating_order} (i) and (iii)), which means that its reduced boundary column was already stored on \cref{line_alg_velocech_sigma_crowded}.
It remains to consider uncrowded $\tau$ all of whose iterations are skipped by \cref{line_alg_velocech_if_reduce_continue} or \cref{line_alg_velocech_if_reduce_break} before reaching \cref{line_velocech_C_partial_grade_tau} of $\tau$'s iteration of the for loop.
Let $\rho$ be a facet of $\tau$.
We have $\gr(\rho)<\gr(\tau)$, and for every $\tau' = \rho\cup \{c'\}$ not enumerated after $\tau = \rho\cup \{c\}$ on \cref{line_velocech_for_cofacet}, we have $\dist(a,c')\leq \dist(a,c) < \gr(\tau)$ (both strict inequalities due to uncrowdedness of $\tau$).
Thus, $(\{\rho\},\gr(\tau), \tau)$ would be reduced to zero by \cref{algo_reduce} for every facet $\rho$ of $\tau$.
These columns add up to $(\partial(\tau),\gr(\tau), \tau)$, the boundary column of $\tau$, which would therefore also be reduced to zero by \cref{algo_reduce}.
\end{proof}

Our main focus is on practical speed rather than theoretical complexity, and for unbounded ambient dimension, our algorithm does not improve on the standard bound of $O(n^{3k+4})$ \cite{standard_alg}.
With fixed ambient dimension, \cref{cor_bound} should be possible to generalize to prove that the expected number of uncrowded simplices is linear under mild assumptions.
This would give an improvement on the theoretical complexity if we check if $\tau$ is crowded for every $\tau$ in the cofacet loop and skip if it is (this check takes $O(n)$ for each of $O(n^{k+2})$ simplices and leaves a linear number of columns to be reduced), but it makes the practical runtime much worse, so we do not use this version of the algorithm.
\medskip

\subparagraph*{Implementation insights} 
We implemented a version of the algorithm above for degree-one homology.
We only consider the distances between points, and do not take into account any geometry beyond that.
As a result, high ambient dimension only slows down computations of distances between points, so it does not have a huge effect on running time.
Intrinsic dimension matters much more, because high-dimensional geometry causes our skips to fire less often.
One simple reason is that crowded simplices become much rarer in high dimension; for instance, triangles tend to become close to equilateral and therefore not self-crowded.

The columns added on \cref{line_alg_velocech_sigma_crowded} help more than what is immediately obvious.
Even though we do not reduce columns in order, these columns are always ready to be added to a column we are reducing, which help us reduce a column further the first time we encounter it.
This makes \cref{line_alg_velocech_if_reduce_continue,line_alg_velocech_if_reduce_break} more likely to fire, improving runtime.
In the implementation, we are using exhaustive reduction rather than what is described in \cref{algo_reduce}, and the columns from \cref{line_alg_velocech_sigma_crowded} make sure that the support of the other stored columns are supported only on uncrowded edges, making them sparser, which turns out to decrease the runtime significantly.

In the implementation, we added a several other checks allowing us to skip cofaces, not all of which are discussed here.
We implement \cref{line_alg_velocech_if_reduce_break} in a way that keeps track of an upper threshold $\gr_{\upper}$, which is the smallest grade at which $\{\rho\}$ reduces to $0$.
Then all cofacets~$\tau$ in the loop with $\gr(\tau) \geq \gr_{\upper}$ can be skipped.
Let $R(p,q,s)$ be the radius of the Gabriel ball of $\tau = \{p,q,s\}$, which is the grade of $\tau$ if $\tau$ is uncrowded by Observation~\ref{lem_compare}. 
The following lemma allows us to define a lower threshold as well.

\begin{restatable}{lemma}{pqrDiameter}
\label[lemma]{lem_pqrDiameter}
Let $p,q,r,s \in P$ with $r\in B(p,q)$ and $R(p,q,s) \leq R(p,q,r)$.
Then $\{p,q,s\}$ is crowded.
\end{restatable}

When we loop through cofacets of $\{p,q\}$, we record the largest $\gr_{\low} = D(p,q,r)$ we encounter with $r\in B(p,q)$.
\cref{lem_pqrDiameter} says that any $\tau = \{p,q,s\}$ with $\gr(\tau) \leq \gr_{\low}$ can be skipped.
If we get $\gr_{\upper} \leq\gr_{\low}$ at any point, the cofacet loop can be exited.
This highlights how our setup lets us to plug and play with different optimizations combining geometry and linear algebra to improve efficiency.

\section{Experiments}\label{sec_experiments}

In this section, we present experiments testing our implementation \cite{velocech_github_repo} against the software available in the literature to obtain filtrations with the same theoretical guarantees, i.e.,~$\alpha$ and \v{C}ech filtrations. 
We do not compare to VR filtrations, as they do not have the same theoretical guarantees on the nose. 
\begin{table}[h!]
\caption{Mean running time (s) over 5 random samples (noise 0.05) on the $(n-1)$-sphere in dimension $n$ (dim) with $n=3,4,5,6,9,20,50,100$, for increasing numbers of points. Timeout at 10 minutes. 10m+ means the timeout was reached; OOM that the computation ran out of memory; $^\dagger$: by some of the 5 runs; -- means not run, because the timeout or the memory limit was reached on fewer points; ? means unexpected, unexplained behavior. Best of each column in bold.}
\label{tab:time-dspheres}
\centering\setlength{\tabcolsep}{2pt}%
\def\resultsfs{\fontsize{8.5}{7}\selectfont}%
\begin{tabular}{>{\resultsfs}c>{\resultsfs}l>{\resultsfs}r>{\resultsfs}r>{\resultsfs}r>{\resultsfs}r>{\resultsfs}r>{\resultsfs}r>{\resultsfs}r>{\resultsfs}r>{\resultsfs}r>{\resultsfs}r>{\resultsfs}r>{\resultsfs}r>{\resultsfs}r}
\toprule
\multicolumn{2}{>{\resultsfs}c}{ } & \multicolumn{13}{>{\resultsfs}c}{Number of points} \\
\cmidrule(l{3pt}r{3pt}){3-15}
dim & alg & 0.5K & 1K & 1.5K & 2K & 2.5K & 3K & 4K & 5K & 6K & 7K & 8K & 9K & 10K \\
\midrule
\multirow{4}{*}{3} & \velocech & \textbf{0.017} & 0.062 & 0.14 & 0.25 & 0.38 & 0.58 & 1.10 & 1.85 & 2.90 & 4.16 & 5.69 & 7.29 & 9.26 \\
 & \gudhia & 0.021 & \textbf{0.046} & \textbf{0.072} & \textbf{0.097} & \textbf{0.13} & \textbf{0.15} & \textbf{0.20} & \textbf{0.27} & \textbf{0.34} & \textbf{0.41} & \textbf{0.48} & \textbf{0.54} & \textbf{0.60} \\
 & \gudhic & 14.4 & 192.3 & OOM & -- & -- & -- & -- & -- & -- & -- & -- & -- & -- \\
 & \alphadual & 1.15 & 8.27 & 29.2 & 72.1 & 141.2 & 241.0 & 571.0 & 10m+ & -- & -- & -- & -- & -- \\
\midrule
\multirow{4}{*}{4} & \velocech & \textbf{0.020} & \textbf{0.077} & \textbf{0.16} & \textbf{0.28} & \textbf{0.46} & \textbf{0.68} & \textbf{1.35} & \textbf{2.18} & 3.36 & 4.74 & 6.49 & 8.26 & 10.6 \\
 & \gudhia & 0.17 & 0.42 & 0.70 & 0.98 & 1.28 & 1.56 & 2.03 & 2.47 & \textbf{3.01} & \textbf{3.53} & \textbf{4.25} & \textbf{5.12} & \textbf{5.17} \\
 & \gudhic & 15.7 & 406.4 & OOM & -- & -- & -- & -- & -- & -- & -- & -- & -- & -- \\
 & \alphadual & 1.30 & 9.49 & 33.5 & 81.7 & 158.8 & 283.3 & 10m+ & -- & -- & -- & -- & -- & -- \\
\midrule
\multirow{4}{*}{5} & \velocech & \textbf{0.030} & \textbf{0.097} & \textbf{0.21} & \textbf{0.38} & \textbf{0.61} & \textbf{0.90} & \textbf{1.93} & \textbf{3.12} & \textbf{4.65} & \textbf{6.20} & \textbf{8.47} & \textbf{11.0} & \textbf{13.6} \\
 & \gudhia & 1.33 & 3.34 & 5.57 & 7.99 & 10.5 & 12.0 & 16.9 & 21.9 & 27.1 & 32.3 & 37.5 & 42.7 & 48.2 \\
 & \gudhic & 16.8 & 525.8 & OOM & -- & -- & -- & -- & -- & -- & -- & -- & -- & -- \\
 & \alphadual & 1.87 & 12.2 & 40.9 & 96.5 & 185.0 & 315.6 & 10m+ & -- & -- & -- & -- & -- & -- \\
\midrule
\multirow{4}{*}{6} & \velocech & \textbf{0.037} & \textbf{0.14} & \textbf{0.30} & \textbf{0.53} & \textbf{0.84} & \textbf{1.37} & \textbf{2.51} & \textbf{4.04} & \textbf{6.77} & \textbf{8.76} & \textbf{12.6} & \textbf{15.6} & \textbf{20.3} \\
 & \gudhia & 9.49 & 24.9 & 44.1 & 62.2 & 83.2 & 105.5 & 153.5 & 203.8 & 254.0 & 315.1 & 374.7 & 421.3 & 485.4 \\
 & \gudhic & 17.4 & 414.1 & OOM & -- & -- & -- & -- & -- & -- & -- & -- & -- & -- \\
 & \alphadual & 2.78 & 16.9 & 53.6 & 122.2 & 229.3 & 383.4 & 10m+ & -- & -- & -- & -- & -- & -- \\
\midrule
\multirow{4}{*}{9} & \velocech & \textbf{0.094} & \textbf{0.38} & \textbf{0.92} & \textbf{1.66} & \textbf{2.71} & \textbf{3.89} & \textbf{7.32} & \textbf{13.7} & \textbf{22.2} & \textbf{35.6} & \textbf{46.9} & \textbf{60.9} & \textbf{84.6} \\
 & \gudhia & 10m+ & -- & -- & -- & -- & -- & -- & -- & -- & -- & -- & -- & -- \\
 & \gudhic & 19.0 & 10m+ & -- & -- & -- & -- & -- & -- & -- & -- & -- & -- & -- \\
 & \alphadual & 19.9 & 131.2 & 383.2 & 10m+ & -- & -- & -- & -- & -- & -- & -- & -- & -- \\
\midrule
\multirow{4}{*}{20} & \velocech & \textbf{0.69} & \textbf{4.09} & \textbf{11.5} & \textbf{25.8} & \textbf{45.9} & \textbf{72.6} & \textbf{168.6} & \textbf{296.4} & \textbf{488.0} & 10m+ & -- & -- & -- \\
 & \gudhia & 10m+ & -- & -- & -- & -- & -- & -- & -- & -- & -- & -- & -- & -- \\
 & \gudhic & 22.0 & 10m+ & -- & -- & -- & -- & -- & -- & -- & -- & -- & -- & -- \\
 & \alphadual & 268.8 & 10m+ & -- & -- & -- & -- & -- & -- & -- & -- & -- & -- & -- \\
\midrule
\multirow{4}{*}{50} & \velocech & \textbf{1.67} & \textbf{11.8} & \textbf{39.9} & \textbf{94.3} & \textbf{179.1} & \textbf{308.4} & 10m+ & -- & -- & -- & -- & -- & -- \\
 & \gudhia & 10m+ & -- & -- & -- & -- & -- & -- & -- & -- & -- & -- & -- & -- \\
 & \gudhic & 28.6 & 10m+ & -- & -- & -- & -- & -- & -- & -- & -- & -- & -- & -- \\
 & \alphadual & 95.4? & 10m+ & -- & -- & -- & -- & -- & -- & -- & -- & -- & -- & -- \\
\midrule
\multirow{4}{*}{100} & \velocech & \textbf{2.91} & \textbf{22.2} & \textbf{73.5} & \textbf{165.3} & \textbf{326.5} & 10m+ & -- & -- & -- & -- & -- & -- & -- \\
 & \gudhia & 10m+ & -- & -- & -- & -- & -- & -- & -- & -- & -- & -- & -- & -- \\
 & \gudhic & 39.6 & OOM & -- & -- & -- & -- & -- & -- & -- & -- & -- & -- & -- \\
 & \alphadual & 120.1? & 10m+ & -- & -- & -- & -- & -- & -- & -- & -- & -- & -- & -- \\
\bottomrule
\end{tabular}
\end{table}
The code to reproduce these experiments is available at \cite{exp_github_repo}, and will be made public after the review process. 
We tested our method against a \texttt{c++} implementation of \cite{carlsson2024computing}, denoted \alphadual, as well as the $\alpha$ and \v{C}ech filtrations in GUDHI \cite{maria2014gudhi}, denoted by \gudhia and \gudhic, respectively. 
While the latter two were already available in \texttt{c++}, \alphadual from \cite{carlsson2024computing} is only implemented in MAPLE. 
To make a fairer comparison, we used an LLM to implement the code of \cite{carlsson2024computing} in \texttt{c++}, checking that it reproduces the outputs of the experiments in the paper and that it was more efficient (by a factor of 10 or 100) than the times recorded in \cite{carlsson2024computing}. 
To increase efficiency, we also computed \alphadual and \gudhia only up to $r = \mathrm{diam}/2$, instead of $r=\infty$, and timed the computation including the diameter's calculation (after having checked that it was faster than keeping $r=\infty$). 

In all cases, we computed up to dimension two simplices. 
We remark that \velocech is the only code computing the barcode (up to $H_1$), while the other codes only compute the filtration and would need the additional step of matrix reduction to obtain the barcodes.
Hence, our comparison is potentially unfair against our code. 
Nonetheless, as shown in \cref{tab:time-dspheres,tab:mem-dspheres} and \cref{app_full_exp}, our implementation is still more efficient, time- and memory-wise, once the ambient dimension is greater than four. 

We ran all experiments on a workstation with an 13th Gen Intel(R) Core i7-13700 CPU (16 cores)
and 32~GB of RAM, running Windows~11 (version 23H2, build 22631). 
All codes were compiled with GCC~16.2.0 (MSYS2 UCRT64): alphadual with optimization flags
\texttt{-O3 -march=native}, using DAQP~0.10.3 for the quadratic programs and nanoflann~1.14.0
for the neighbour search; GUDHI~3.11.0 (with CGAL~6.2, precision \emph{fast}) and \velocech
with \texttt{-O3}, both statically linked. 
Neither \alphadual nor GUDHI are parallelized;
\velocech parallelizes its distance computations with OpenMP and uses all available cores.
\medskip

We generated the inputs using \cite{tadasets}. 
The details for reproducing the exact inputs are in \cite{exp_github_repo}. 
We generated 5 random samples of a torus in ambient dimensions $3,6,9,20,50,100$ for 
$500$ points up to $3000$ with an increment of $500$ points, and then from $4000$ to $10000$ points with an increment of $1000$ points. 
Similarly, we generated the same number of points and samples for the $n$-sphere for $n=3,6,9,20,50,100$ in ambient dimension~$m$, where $m=n+1,\dots, 100$, and for the $n$-sphere in dimension $n+1$ for $n=3,4$.
\medskip 

We recorded running time and peak memory, averaged over the 5 iterations in each case. 
An indicative sample of the results is presented in \cref{tab:time-dspheres,tab:mem-dspheres}, respectively. 
Full experimental results are found in \cref{app_full_exp}.
Both for the torus (with low intrinsic ambient dimension) and the $d$-sphere (with increasing intrinsic and ambient dimension), \velocech is outperformed by \gudhia only in ambient dimensions three or four, and not in all instances, and never by \alphadual or \gudhic. 
As soon as the ambient dimension is five or higher, \velocech is faster by one, two, or even three orders of magnitude; \gudhia is no longer a practical option, and while \alphadual scales better with the dimension, it is not competitive against \velocech.
We noticed a curious speed-up in \alphadual for the 49- and 99-sphere, which remained after re-testing and for which we currently do not have an explanation.
\gudhic is not competitive against any of the others until the ambient dimension is at least $9$, where it is faster than \gudhia and \alphadual, but remains one or two orders of magnitude slower than \velocech.
In particular, \velocech outperforms the other methods in ambient dimension at least five by two or three orders of magnitude. 

The peak memory used by \velocech is almost completely agnostic to ambient dimension (see \cref{app_full_exp}) and grows very slowly with intrinsic dimension, beating the other methods by a factor of $>3$ for the 5-sphere, and by several orders of magnitude for high-dimensional spheres.

\begin{table}[h!]
\caption{Mean peak memory (MB) over 5 random samples (noise 0.05) on the $(n-1)$-sphere in dimension $n$ (dim) with $n=3,4,5,6,9,20,50,100$, for increasing numbers of points. 10m+, OOM, --, and ? as in Table~\ref{tab:time-dspheres}. Lowest of each column in bold.}
\label{tab:mem-dspheres}
\centering\setlength{\tabcolsep}{2pt}%
\def\resultsfs{\fontsize{8.5}{7.2}\selectfont}
\begin{tabular}{>{\resultsfs}c>{\resultsfs}l>{\resultsfs}r>{\resultsfs}r>{\resultsfs}r>{\resultsfs}r>{\resultsfs}r>{\resultsfs}r>{\resultsfs}r>{\resultsfs}r>{\resultsfs}r>{\resultsfs}r>{\resultsfs}r>{\resultsfs}r>{\resultsfs}r}
\toprule
\multicolumn{2}{>{\resultsfs}c}{ } & \multicolumn{13}{>{\resultsfs}c}{Number of points} \\
\cmidrule(l{3pt}r{3pt}){3-15}
dim & alg & 0.5K & 1K & 1.5K & 2K & 2.5K & 3K & 4K & 5K & 6K & 7K & 8K & 9K & 10K \\
\midrule
\multirow{4}{*}{3} & \velocech & 5.0 & 14.2 & 29.0 & 49.9 & 76.8 & 109 & 192 & 300 & 438 & 593 & 769 & 961 & 1184 \\
 & \gudhia & \textbf{3.8} & \textbf{7.2} & \textbf{8.6} & \textbf{11.8} & \textbf{13.8} & \textbf{15.3} & \textbf{22.3} & \textbf{25.5} & \textbf{29.2} & \textbf{40.2} & \textbf{42.9} & \textbf{46.2} & \textbf{49.2} \\
 & \gudhic & 4017 & 31924 & OOM & -- & -- & -- & -- & -- & -- & -- & -- & -- & -- \\
 & \alphadual & 9.5 & 31.6 & 75.6 & 120 & 194 & 296 & 473 & 10m+ & -- & -- & -- & -- & -- \\
\midrule
\multirow{4}{*}{4} & \velocech & \textbf{5.0} & \textbf{14.3} & \textbf{29.2} & 50.2 & 77.2 & 109 & 193 & 301 & 440 & 594 & 771 & 963 & 1185 \\
 & \gudhia & 11.7 & 23.6 & 39.0 & \textbf{47.8} & \textbf{61.6} & \textbf{78.6} & \textbf{97.0} & \textbf{142} & \textbf{160} & \textbf{180} & \textbf{213} & \textbf{240} & \textbf{294} \\
 & \gudhic & 4344 & 34539 & OOM & -- & -- & -- & -- & -- & -- & -- & -- & -- & -- \\
 & \alphadual & 10.3 & 32.6 & 76.8 & 120 & 194 & 296 & 10m+ & -- & -- & -- & -- & -- & -- \\
\midrule
\multirow{4}{*}{5} & \velocech & \textbf{5.2} & \textbf{14.6} & \textbf{29.7} & \textbf{50.7} & \textbf{78.2} & \textbf{110} & \textbf{194} & \textbf{303} & \textbf{441} & \textbf{596} & \textbf{774} & \textbf{966} & \textbf{1189} \\
 & \gudhia & 63.1 & 145 & 218 & 314 & 383 & 542 & 681 & 846 & 1180 & 1324 & 1462 & 1625 & 2047 \\
 & \gudhic & 4445 & 35355 & OOM & -- & -- & -- & -- & -- & -- & -- & -- & -- & -- \\
 & \alphadual & 13.9 & 45.3 & 81.6 & 140 & 206 & 296 & 10m+ & -- & -- & -- & -- & -- & -- \\
\midrule
\multirow{4}{*}{6} & \velocech & \textbf{5.3} & \textbf{15.1} & \textbf{30.5} & \textbf{51.6} & \textbf{79.8} & \textbf{112} & \textbf{197} & \textbf{306} & \textbf{445} & \textbf{600} & \textbf{779} & \textbf{973} & \textbf{1196} \\
 & \gudhia & 374 & 1018 & 1586 & 2340 & 3071 & 4112 & 5422 & 6775 & 8973 & 10644 & 12247 & 13496 & 16854 \\
 & \gudhic & 5274 & 41976 & OOM & -- & -- & -- & -- & -- & -- & -- & -- & -- & -- \\
 & \alphadual & 35.2 & 79.9 & 150 & 193 & 317 & 399 & 10m+ & -- & -- & -- & -- & -- & -- \\
\midrule
\multirow{4}{*}{9} & \velocech & \textbf{6.6} & \textbf{17.7} & \textbf{35.8} & \textbf{58.3} & \textbf{90.2} & \textbf{124} & \textbf{215} & \textbf{330} & \textbf{476} & \textbf{642} & \textbf{829} & \textbf{1029} & \textbf{1261} \\
 & \gudhia & 10m+ & -- & -- & -- & -- & -- & -- & -- & -- & -- & -- & -- & -- \\
 & \gudhic & 5722 & 10m+ & -- & -- & -- & -- & -- & -- & -- & -- & -- & -- & -- \\
 & \alphadual & 271 & 781 & 1554 & 10m+ & -- & -- & -- & -- & -- & -- & -- & -- & -- \\
\midrule
\multirow{4}{*}{20} & \velocech & \textbf{12.1} & \textbf{40.1} & \textbf{84.0} & \textbf{138} & \textbf{203} & \textbf{293} & \textbf{504} & \textbf{826} & \textbf{1104} & 10m+ & -- & -- & -- \\
 & \gudhia & 10m+ & -- & -- & -- & -- & -- & -- & -- & -- & -- & -- & -- & -- \\
 & \gudhic & 7756 & 10m+ & -- & -- & -- & -- & -- & -- & -- & -- & -- & -- & -- \\
 & \alphadual & 2955 & 10m+ & -- & -- & -- & -- & -- & -- & -- & -- & -- & -- & -- \\
\midrule
\multirow{4}{*}{50} & \velocech & \textbf{12.6} & \textbf{45.2} & \textbf{107} & \textbf{177} & \textbf{261} & \textbf{424} & 10m+ & -- & -- & -- & -- & -- & -- \\
 & \gudhia & 10m+ & -- & -- & -- & -- & -- & -- & -- & -- & -- & -- & -- & -- \\
 & \gudhic & 12727 & 10m+ & -- & -- & -- & -- & -- & -- & -- & -- & -- & -- & -- \\
 & \alphadual & 2962? & 10m+ & -- & -- & -- & -- & -- & -- & -- & -- & -- & -- & -- \\
\midrule
\multirow{4}{*}{100} & \velocech & \textbf{11.3} & \textbf{37.6} & \textbf{88.9} & \textbf{141} & \textbf{225} & 10m+ & -- & -- & -- & -- & -- & -- & -- \\
 & \gudhia & 10m+ & -- & -- & -- & -- & -- & -- & -- & -- & -- & -- & -- & -- \\
 & \gudhic & 21142 & OOM & -- & -- & -- & -- & -- & -- & -- & -- & -- & -- & -- \\
 & \alphadual & 2963? & 10m+ & -- & -- & -- & -- & -- & -- & -- & -- & -- & -- & -- \\
\bottomrule
\end{tabular}
\end{table}

In conclusion, our experiments show that \velocech is competitive in dimensions $4$ to $5$ depending on the number of points, and dominates in dimensions $\geq 6$ both in runtime and memory.
In high dimensions, \velocech can compute \v{C}ech barcodes for about ten times as many points as what was possible with previous methods with the same amount of resources.
\medskip

\paragraph*{Acknowledgements}
We thank Digital Futures for supporting this collaboration through the Summer Early Career Program. 
We also thank Ioana O.~Bercea for discussions in the initial parts of the project. 
This work was partially supported by Simons Foundation [MPS-TSM-00007525, BG], the Wallenberg AI, Autonomous System and Software Program (WASP), the Swedish e Research Centre (SeRC) and the Göran Gustafsson Foundation.

\paragraph*{AI Disclosure}
The paper was written entirely by the authors. Claude was used to produce the scripts for the experiments (creating inputs, bash script wrappers, Python wrappers to write results to Excel, and then from Excel to LaTeX tables) and to implement one piece of software from the literature in C++ (alphadual). The latter was only available in MAPLE and was not optimized. We used Claude to make an implementation in C++ and wrote scripts to compare the outputs with the ones tested in the original alphadual paper. Our code was originally written by the authors, but then was further optimized using Claude Opus 5.5. The AI optimization led to large speedups, much of it through clever data structure handling, parallellization, etc. AI did not contribute to any part of the algorithm described in the paper except the idea of using exhaustive reduction, and (without having done extensive experiments) the implementation was already clearly faster than alphadual before AI got involved. Claude was used to create supporting files for the Velocech GitHub repository. The authors take full responsibility for the final correctness of the implementations.

\bibliography{references}

\appendix

\section{Omitted Proofs and Lemmas}
\label[appendix]{app_lemmas}
In this section, we provide proofs and lemmas that were omitted from the main text.

We begin with a lemma showing that our definition of \v{C}ech filtration
(\cref{def_cech}) is equivalent to the standard one, for instance, the one given in~\cite[Sec
III]{edelsbrunner2010computational}.

\begin{lemma}
\label[lemma]{lem_cech_def_equivalent}
For $p \in P$, let $B_r(p)$ denote the closed ball with radius $r$ centered at $p$. Then for all $r\geq 0$,
    \begin{align*}
        {\Ch}_{r}(P) = \{\sigma \subseteq P \mid \bigcap_{p \in \sigma} B_r(p) \neq \emptyset \}.
    \end{align*}
\end{lemma}

\begin{proof}
Let $r'$ be the radius of $B(\sigma)$ and let c denote the center of $B(\sigma)$.
By \cref{def_cech}, $\sigma\in {\Ch}_{r}(P)$ if and only if $r'\leq r$.
As~$\sigma$ is contained in $B(\sigma)$, all points of $\sigma$ are at most distance $r'$ from $c$. Because $B(\sigma)$ is the minimum ball containing $\sigma$, we know there is no $c'$ with this property for $r''<r'$.
Thus, $\sigma$ is in the right-hand side if and only if $r'\leq r$.
\end{proof}

Next, we provide a proof that
\texorpdfstring{\cref{ass_generic}}{k} holds with probability one.
\begin{lemma}
\label[lemma]{lemma_generic}
Let $P$ be a finite set of points drawn independently from a measure on $\R^d$ defined by a probability density function.
Then $P$ satisfies \cref{ass_generic} with probability one.
\end{lemma}
\begin{proof}
Let $X$ be the event that $P$ contains multiple identical points or that there is a simplex~$\sigma$ and point $p\in P\setminus \sigma$ such that $p$ lies on the boundary of the MEB of $\sigma$.
Single points and the boundary of the minimal enclosing ball of any simplex $\sigma$ have measure zero, so $X$ is a union of finitely many probability-zero events, and thus has probability zero.

Suppose $P$ does not satisfy \cref{ass_generic}.
We want to show that this implies $X$.
Then there is a ball $B$ such that $S_B$ has two minimal elements $\sigma$ and $\sigma'$.
We can assume that $\sigma$ and $\sigma'$ both contain at least two points; if not, $B$ consists of a single point with multiplicity more than one in $P$, which is part of the event $X$.
Pick $p\in \sigma'$.
Then $p$ is on the boundary of $B$, because if not, $\sigma' \setminus \{p\}$ would have $B$ as its MEB, contradicting the minimality of $\sigma'$.
This means that the failure of \cref{ass_generic} implies the probability zero event $X$.
\end{proof}

Next, we give the proof of \cref{lem_alternating_order_exists} from \cref{sec_uncrowded}, restated below.

\alternatingorder*

\begin{proof}
First, we show the order is monotone. 
If $\gr(\sigma) < \gr(\sigma')$, we cannot
have $\sigma' \subseteq \sigma$. 
Suppose then, that $\gr(\sigma) =
\gr(\sigma')$. 
Then either $B(\sigma) < B(\sigma')$, or they have the same MEB but, because $<$ is a total monotone order on simplices, $\sigma'\setminus\{p_B\} \not\subseteq \sigma \setminus \{p_B\}$.
In either case, $\sigma'\not\subseteq \sigma$.
Preserving grade (\cref{alt_ord_1}) then gives the second condition needed for the order to be compatible with the \v{C}ech filtration, thus satisfying condition (i) of being an alternating order (\cref{def:alternating}).

Next, we consider condition (ii) of \cref{def:alternating}. Let $\sigma \preceq
\sigma' \preceq \sigma''$, and suppose~$\sigma, \sigma'' \in S_B$. Then $\gr(\sigma)=\gr(\sigma'')$, so $\sigma'$ must also have
this grade. But then if $\sigma'\not\in S_B$, we must have $B(\sigma) < B(\sigma') < B(\sigma'')$, contradicting $B(\sigma)= B(\sigma'')$.

Finally, to show (iii) of \cref{def:alternating}, it suffices to show that for any simplex $\tau$ and ball $B$ with $|S_B|\geq 2$, $\tau$ is in $S_B$ if and only if $\tau\cup \{p_B\}$ is.
If $\tau \in S_B$, then $p_B\in B(\tau)$, so $B(\tau) = B(\tau\cup \{p_B\})$.
If $\tau \cup \{p_B\} \in S_B$, then $B(\sigma_B)=B(\tau \cup \{p_B\})$.
Because 
$\sigma_B \sse \tau \sse \tau \cup \{p_B\}$ by minimality of $\sigma_B$, we get $B(\sigma_B) = B(\tau) = B(\tau \cup \{p_B\})$.
\end{proof}

Lastly, we give the proof of \cref{lem_pqrDiameter} from \cref{sec_algorithm}, again, restated below.

\pqrDiameter*

\begin{proof}
Let $B = B(\{p,q,s\})$.
It suffices to show that $r\in B$, since that implies $B(\{p,q,r,s\}) = B$.
By restricting to a 3-dimensional subspace containing $p,q,r,s$, we can assume without loss of generality that $d=3$.
The \emph{filled lemon} $L(x)$ of $p,q$ and a number $x\geq \dist(p,q)$ is the intersection of all balls of radius $x$ with $p$ and $q$ on its boundary.
For $x\leq y$, we have $L(y)\sse L(x)$.
Let $C$ be the set of centers of the balls defining $L(R(p,q,r))$.
The point in $C$ furthest away from $r$ is the center of $B(\{p,q,r\})$, which means that $r\in L(R(p,q,r)) \sse L(R(p,q,s))\sse B$.
\end{proof}

\section{Upper-Bound for Expected Number of Bars From a Čech Filtration}
\label[appendix]{upper_bound}
In this section, we determine an upper-bound for both the expected number of
bars in a Čech persistence barcode, as well a for the expected number of $k$-
and $(k-1)$-dimensional bars, for a pointset independently and uniformly
distributed in the unit $d$-dimensional ball. We do this by first reinterpreting
a result of Dwyer as the expected number of Gabriel simplices. Then, because the
number of Gabriel simplices is at least as large as the number of \imp
simplices, we combine these facts to obtain our desired bounds.

Because
Gabriel graphs are planar, the number of Gabriel edges is
linear; more precisely, from  \cite[Thm 7]{matula1980properties}, the maximum
number of Gabriel edges is $3n-8$. 
Specifically, for a pointset drawn uniformly at random from
$[0,1]^d$, the expected number of Gabriel edges approaches $2^{d-1}n$
\cite{matula1980properties, devroye1988expected}. 
This is generalized to the
expected number of Gabriel $k$-simplices in \cite{dwyer1993expected}, which we
rephrase below.
\begin{theorem}[Expected Gabriel Simplices {\cite[Thm 1, adapted]{dwyer1993expected}}]
\label{thm_dwyer}
    Let $P$ be a set of $n$ independent and uniformly distributed points in the
    $d$-dimensional unit ball. Then, fixing $k$ and $d$ and letting $n$ grow
    without bound, the expected number of Gabriel $k$-simplices is $G_{k,d} n$,
    where $G_{k,d}$ is the constant given by
    \begin{align*}
        G_{k,d} = \frac{2\pi^{k/2} d^{k-1}}{k(k+1)} \left(B\left(\frac{dk}{2}, \frac{d-k+1}{2} \right)\right) ^{-1}\left(\frac{\Gamma(d/2)}{\Gamma((d+1)/2)}\right)^k.
        \end{align*}
\end{theorem}
Here, $\Gamma$ is the \emph{Gamma function}, i.e., the common extension of
factorial to real or complex numbers, and $B(x,y) =
(\Gamma(x)\Gamma(y)/\Gamma(x+y)$ is the \emph{Beta function}; see, e.g.,~\cite[Chap 1]{andrews1999special}.
Reassuringly, for the specific case~$k=1$ we recover the expected number of
Gabriel edges shown in~\cite{matula1980properties, devroye1988expected}, i.e.,
we have $G_{1,d}n = 2^{d-1}n$.

Actually,~\cite[Thm 1]{dwyer1993expected} is phrased with a slightly different
goal in mind; $G_{k,d}$ is rather given as a lower-bound for a constant related
to the expected number of $k$-dimensional faces of the Voronoi diagram.
Because all \imp simplices are Gabriel, we instead utilize~$G_{k,d} n$ as an
upper-bound for the expected number of \imp simplices.

\begin{figure}[h]
\centering
    \begin{subfigure}[l]{0.49\textwidth}
        \centering
        \includegraphics[height=1.2in]{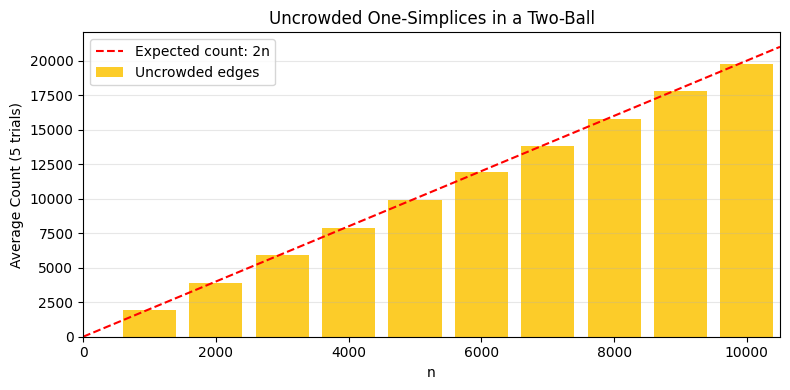}
    \end{subfigure}%
    \hfill
    \begin{subfigure}[r]{0.49\textwidth}
        \centering
        \includegraphics[height=1.2in]{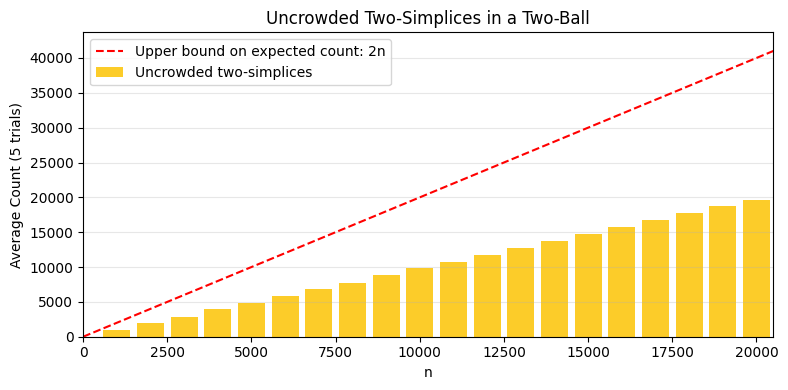}
    \end{subfigure}%

    \begin{subfigure}[l]{0.49\textwidth}
        \centering
        \includegraphics[height=1.2in]{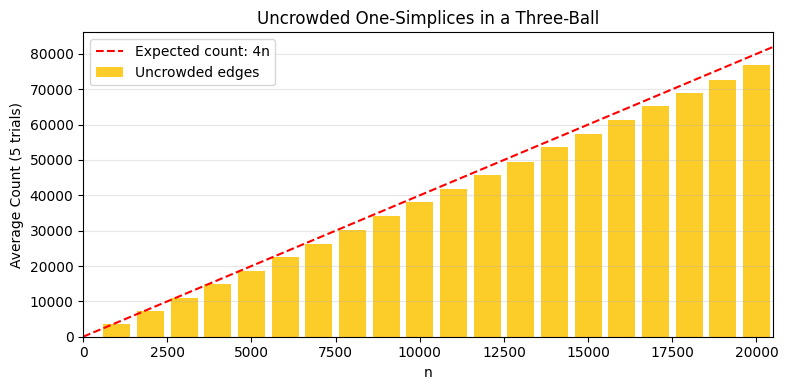}
    \end{subfigure}
    \hfill
    \begin{subfigure}[r]{0.49\textwidth}
        \centering
        \includegraphics[height=1.2in]{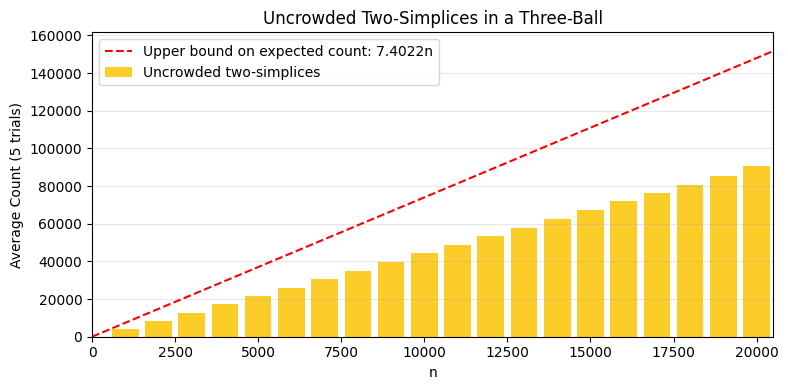}
    \end{subfigure}

    \begin{subfigure}[l]{0.49\textwidth}
        \centering
        \includegraphics[height=1.2in]{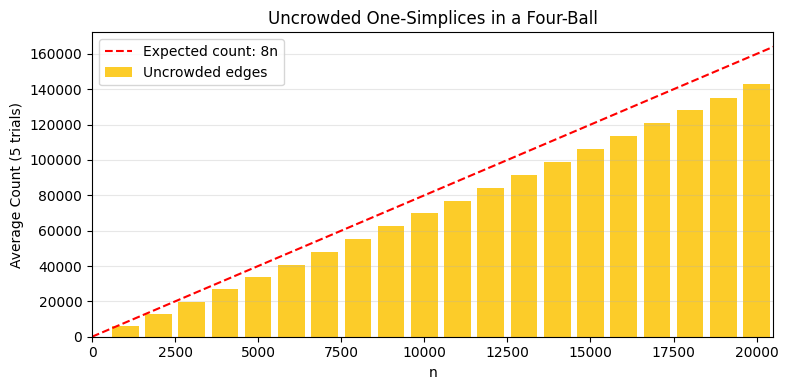}
    \end{subfigure}
    \hfill
    \begin{subfigure}[r]{0.49\textwidth}
        \centering
        \includegraphics[height=1.2in]{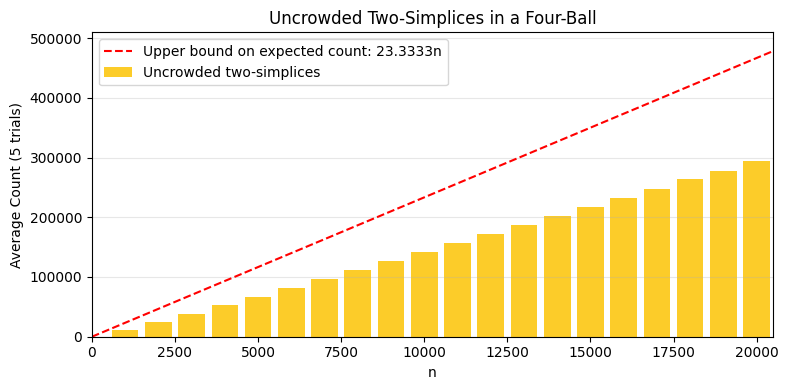}
    \end{subfigure}

    \begin{subfigure}[l]{0.49\textwidth}
        \centering
        \includegraphics[height=1.2in]{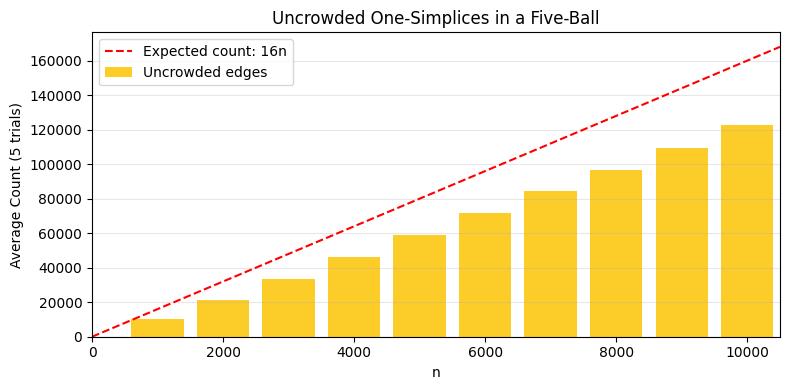}
    \end{subfigure}
    \hfill
    \begin{subfigure}[r]{0.49\textwidth}
        \centering
    \includegraphics[height=1.2in]{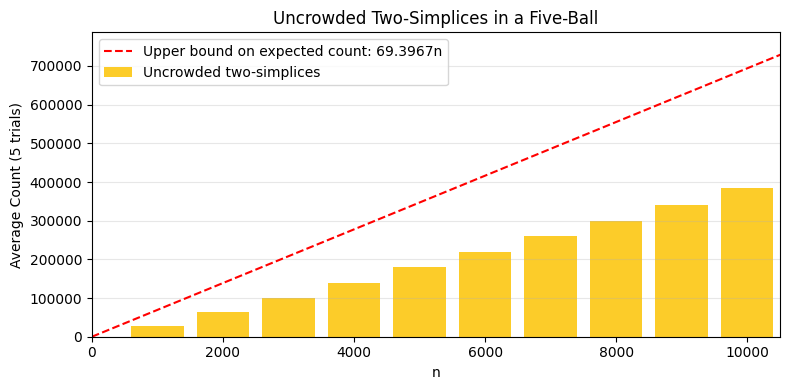}
    \end{subfigure}
    \caption{Comparing $G_{k,d}n$ from \cref{thm_dwyer} and \cref{cor_bound}, with actual average counts of uncrowded edges (left) and triangles (right) in various dimensions (rows) as $n$ increases.}
    \label{fig:expectationfigures}
\end{figure}

\begin{corollary}[Upper-Bound for Expected \Imp Simplices]
\label[corollary]{cor_bound}
    In the setting of \cref{thm_dwyer}, the expected number of $k$-dimensional \imp simplices is no more than $G_{k,d} n$.
\end{corollary}

\Cref{fig:expectationfigures} illustrates this relationship in two settings. First, when $k=1$ (left column), $G_{1,d}$ is simply the expected count, as Gabriel edges are the same as \imp edges (see Observation~\ref{lem_compare}). The fact that the difference between $G_{1,d}n$ and actual count seems to become larger as~$d$ increases is likely explained by boundary effects. Namely, points close to the boundary of the unit $d$-ball participate in fewer \imp simplices than do points towards the center, and for the dimensions shown, surface area of the ball increases much more rapidly than does its volume. Furthermore, note that in dimension five, we tested a smaller range of $n$ than we did for lower dimensions. As $n$ continues to increase, the yellow bars should eventually rise to meet the dotted line.
Next, \cref{fig:expectationfigures} shows instances of $k=2$ (right column). Here, $G_{2,d}n$ really is an upper-bound on the expected count, as there exist Gabriel triangles that are not \imp.

We relate the bound of \cref{cor_bound} to bounds on expected bar counts in \v{C}ech barcodes.

\begin{lemma}
    In the setting of \cref{thm_dwyer}, the expected total number of bars in the persistence barcode for the Čech
    filtration of $P$ is upper-bounded by
    \begin{align*}
        \frac{1+ \sum_{k=0}^{n-1} G_{k,d}n}{2}.
    \end{align*}
    Furthermore, for a fixed $k$, the expected total number of $k$- and $(k-1)$-dimensional bars is upper-bounded by $G_{k,d} n$.
\end{lemma}
\begin{proof}
    We know that each bar is created and then killed by two distinct \imp
    simplices, with the exception of the infinite zero-dimensional bar that is
    created by a single (\imp) vertex. We also know the maximum dimension of
    simplex is $n-1$. Then, writing $u_k$ to denote the number of \imp
    $k$-simplices, we see that the total number of bars is then $(1 +
    \sum_{k=0}^{n-1} u_k)/2$.
    By \cref{thm_dwyer}, $u_k \leq G_{k,d} n$, for each $k$, and the result follows. 

    To obtain the bound for the expected total number of $k$- and $(k-1)$-dimensional bars we use the fact that $k$ simplices always either create a $k$-dimensional bar or cause the end a $(k-1)$-dimensional bar. By \cref{lem_uncrowded_selfcrowded}(a), it is exactly the \imp $k$-simplices that correspond to non-zero bars. Then using the bound of \cref{cor_bound}, we have shown the second claim.
\end{proof}

\section{Full experiments}\label[appendix]{app_full_exp}

We report here the full results of the experiments, an indicative sample of which was presented in \cref{sec_experiments}. 

\begin{table}[h]
\caption{Mean running time (s) over 5 random samples (noise 0.05) on the 2-sphere in dimensions 3, 6, 9, 20, 50 and 100 (dim), for increasing numbers of points. Notation as in Table~\ref{tab:time-dspheres}. Best of each column in bold.}
\label{tab:time-2sphere}
\centering\setlength{\tabcolsep}{2pt}%
\def\resultsfs{\fontsize{8.5}{7.2}\selectfont}
\begin{tabular}{>{\resultsfs}c>{\resultsfs}l>{\resultsfs}r>{\resultsfs}r>{\resultsfs}r>{\resultsfs}r>{\resultsfs}r>{\resultsfs}r>{\resultsfs}r>{\resultsfs}r>{\resultsfs}r>{\resultsfs}r>{\resultsfs}r>{\resultsfs}r>{\resultsfs}r}
\toprule
\multicolumn{2}{>{\resultsfs}c}{ } & \multicolumn{13}{>{\resultsfs}c}{Number of points} \\
\cmidrule(l{3pt}r{3pt}){3-15}
dim & alg & 0.5K & 1K & 1.5K & 2K & 2.5K & 3K & 4K & 5K & 6K & 7K & 8K & 9K & 10K \\
\midrule
\multirow{4}{*}{3} & \velocech & \textbf{0.017} & 0.062 & 0.14 & 0.25 & 0.38 & 0.58 & 1.10 & 1.85 & 2.90 & 4.16 & 5.69 & 7.29 & 9.26 \\
 & \gudhia & 0.021 & \textbf{0.046} & \textbf{0.072} & \textbf{0.097} & \textbf{0.13} & \textbf{0.15} & \textbf{0.20} & \textbf{0.27} & \textbf{0.34} & \textbf{0.41} & \textbf{0.48} & \textbf{0.54} & \textbf{0.60} \\
 & \gudhic & 14.4 & 192.3 & OOM & -- & -- & -- & -- & -- & -- & -- & -- & -- & -- \\
 & \alphadual & 1.15 & 8.27 & 29.2 & 72.1 & 141.2 & 241.0 & 571.0 & 10m+ & -- & -- & -- & -- & -- \\
\midrule
\multirow{4}{*}{6} & \velocech & \textbf{0.016} & \textbf{0.061} & \textbf{0.14} & \textbf{0.26} & \textbf{0.43} & \textbf{0.62} & \textbf{1.22} & \textbf{1.95} & \textbf{3.20} & \textbf{4.35} & \textbf{5.85} & \textbf{7.58} & \textbf{9.92} \\
 & \gudhia & 169.6 & 456.7 & 10m+ & -- & -- & -- & -- & -- & -- & -- & -- & -- & -- \\
 & \gudhic & 14.8 & 200.5 & OOM & -- & -- & -- & -- & -- & -- & -- & -- & -- & -- \\
 & \alphadual & 1.47 & 12.2 & 35.7 & 89.6 & 149.3 & 257.6 & 10m+ & -- & -- & -- & -- & -- & -- \\
\midrule
\multirow{4}{*}{9} & \velocech & \textbf{0.018} & \textbf{0.064} & \textbf{0.15} & \textbf{0.28} & \textbf{0.45} & \textbf{0.69} & \textbf{1.32} & \textbf{2.19} & \textbf{3.45} & \textbf{4.92} & \textbf{6.62} & \textbf{8.67} & \textbf{11.0} \\
 & \gudhia & 10m+ & -- & -- & -- & -- & -- & -- & -- & -- & -- & -- & -- & -- \\
 & \gudhic & 15.2 & 257.9 & OOM & -- & -- & -- & -- & -- & -- & -- & -- & -- & -- \\
 & \alphadual & 1.41 & 10.7 & 35.2 & 85.0 & 163.0 & 282.7 & 10m+ & -- & -- & -- & -- & -- & -- \\
\midrule
\multirow{4}{*}{20} & \velocech & \textbf{0.021} & \textbf{0.076} & \textbf{0.19} & \textbf{0.32} & \textbf{0.54} & \textbf{0.82} & \textbf{1.57} & \textbf{2.63} & \textbf{4.13} & \textbf{5.81} & \textbf{8.03} & \textbf{10.2} & \textbf{13.2} \\
 & \gudhia & 10m+ & -- & -- & -- & -- & -- & -- & -- & -- & -- & -- & -- & -- \\
 & \gudhic & 16.8 & 402.9 & OOM & -- & -- & -- & -- & -- & -- & -- & -- & -- & -- \\
 & \alphadual & 1.68 & 13.2 & 46.3 & 110.9 & 216.2 & 373.1 & 10m+ & -- & -- & -- & -- & -- & -- \\
\midrule
\multirow{4}{*}{50} & \velocech & \textbf{0.026} & \textbf{0.10} & \textbf{0.25} & \textbf{0.43} & \textbf{0.72} & \textbf{1.05} & \textbf{2.05} & \textbf{3.43} & \textbf{5.37} & \textbf{7.74} & \textbf{10.3} & \textbf{13.2} & \textbf{16.9} \\
 & \gudhia & 10m+ & -- & -- & -- & -- & -- & -- & -- & -- & -- & -- & -- & -- \\
 & \gudhic & 20.4 & 10m+ & -- & -- & -- & -- & -- & -- & -- & -- & -- & -- & -- \\
 & \alphadual & 2.89 & 23.5 & 78.9 & 180.3 & 351.9 & 10m+ & -- & -- & -- & -- & -- & -- & -- \\
\midrule
\multirow{4}{*}{100} & \velocech & \textbf{0.034} & \textbf{0.13} & \textbf{0.31} & \textbf{0.59} & \textbf{0.96} & \textbf{1.54} & \textbf{2.88} & \textbf{4.83} & \textbf{7.41} & \textbf{10.3} & \textbf{14.3} & \textbf{18.3} & \textbf{23.8} \\
 & \gudhia & 10m+ & -- & -- & -- & -- & -- & -- & -- & -- & -- & -- & -- & -- \\
 & \gudhic & 26.3 & 10m+ & -- & -- & -- & -- & -- & -- & -- & -- & -- & -- & -- \\
 & \alphadual & 4.80 & 38.7 & 126.2 & 298.8 & 10m+ & -- & -- & -- & -- & -- & -- & -- & -- \\
\bottomrule
\end{tabular}
\end{table}

\begin{table}[h]
\caption{Mean running time (s) over 5 random samples (noise 0.05) on the 5-sphere in dimensions 6 and 9, for increasing numbers of points. Notation as in Table~\ref{tab:time-dspheres}. Best of each column in bold.}
\label{tab:time-5sphere}
\centering\setlength{\tabcolsep}{2pt}%
\def\resultsfs{\fontsize{9}{7.5}\selectfont}
\begin{tabular}{>{\resultsfs}c>{\resultsfs}l>{\resultsfs}r>{\resultsfs}r>{\resultsfs}r>{\resultsfs}r>{\resultsfs}r>{\resultsfs}r>{\resultsfs}r>{\resultsfs}r>{\resultsfs}r>{\resultsfs}r>{\resultsfs}r>{\resultsfs}r>{\resultsfs}r}
\toprule
\multicolumn{2}{>{\resultsfs}c}{ } & \multicolumn{13}{>{\resultsfs}c}{Number of points} \\
\cmidrule(l{3pt}r{3pt}){3-15}
dim & alg & 0.5K & 1K & 1.5K & 2K & 2.5K & 3K & 4K & 5K & 6K & 7K & 8K & 9K & 10K \\
\midrule
\multirow{4}{*}{6} & \velocech & \textbf{0.037} & \textbf{0.14} & \textbf{0.30} & \textbf{0.53} & \textbf{0.84} & \textbf{1.37} & \textbf{2.51} & \textbf{4.04} & \textbf{6.77} & \textbf{8.76} & \textbf{12.6} & \textbf{15.6} & \textbf{20.3} \\
 & \gudhia & 9.49 & 24.9 & 44.1 & 62.2 & 83.2 & 105.5 & 153.5 & 203.8 & 254.0 & 315.1 & 374.7 & 421.3 & 485.4 \\
 & \gudhic & 17.4 & 414.1 & OOM & -- & -- & -- & -- & -- & -- & -- & -- & -- & -- \\
 & \alphadual & 2.78 & 16.9 & 53.6 & 122.2 & 229.3 & 383.4 & 10m+ & -- & -- & -- & -- & -- & -- \\
\midrule
\multirow{4}{*}{9} & \velocech & \textbf{0.037} & \textbf{0.14} & \textbf{0.31} & \textbf{0.54} & \textbf{0.88} & \textbf{1.37} & \textbf{2.62} & \textbf{4.28} & \textbf{7.03} & \textbf{9.31} & \textbf{13.5} & \textbf{17.0} & \textbf{21.9} \\
 & \gudhia & 10m+ & -- & -- & -- & -- & -- & -- & -- & -- & -- & -- & -- & -- \\
 & \gudhic & 18.1 & 10m+$^\dagger$ & -- & -- & -- & -- & -- & -- & -- & -- & -- & -- & -- \\
 & \alphadual & 2.89 & 18.5 & 59.6 & 129.4 & 243.1 & 407.6 & 10m+ & -- & -- & -- & -- & -- & -- \\
\bottomrule
\end{tabular}
\end{table}

\begin{table}[h]
\caption{Mean running time (s) over 5 random samples (noise 0.05) on the 8-sphere in dimensions 9, 20, 50 and 100 (dim), for increasing numbers of points. Notation as in Table~\ref{tab:time-dspheres}. Best of each column in bold.}
\label{tab:time-8sphere}
\centering\setlength{\tabcolsep}{2pt}%
\def\resultsfs{\fontsize{9}{7.7}\selectfont}
\begin{tabular}{>{\resultsfs}c>{\resultsfs}l>{\resultsfs}r>{\resultsfs}r>{\resultsfs}r>{\resultsfs}r>{\resultsfs}r>{\resultsfs}r>{\resultsfs}r>{\resultsfs}r>{\resultsfs}r>{\resultsfs}r>{\resultsfs}r>{\resultsfs}r>{\resultsfs}r}
\toprule
\multicolumn{2}{>{\resultsfs}c}{ } & \multicolumn{13}{>{\resultsfs}c}{Number of points} \\
\cmidrule(l{3pt}r{3pt}){3-15}
dim & alg & 0.5K & 1K & 1.5K & 2K & 2.5K & 3K & 4K & 5K & 6K & 7K & 8K & 9K & 10K \\
\midrule
\multirow{4}{*}{9} & \velocech & \textbf{0.094} & \textbf{0.38} & \textbf{0.92} & \textbf{1.66} & \textbf{2.71} & \textbf{3.89} & \textbf{7.32} & \textbf{13.7} & \textbf{22.2} & \textbf{35.6} & \textbf{46.9} & \textbf{60.9} & \textbf{84.6} \\
 & \gudhia & 10m+ & -- & -- & -- & -- & -- & -- & -- & -- & -- & -- & -- & -- \\
 & \gudhic & 19.0 & 10m+ & -- & -- & -- & -- & -- & -- & -- & -- & -- & -- & -- \\
 & \alphadual & 19.9 & 131.2 & 383.2 & 10m+ & -- & -- & -- & -- & -- & -- & -- & -- & -- \\
\midrule
\multirow{4}{*}{20} & \velocech & \textbf{0.11} & \textbf{0.41} & \textbf{1.01} & \textbf{1.82} & \textbf{2.93} & \textbf{4.20} & \textbf{7.91} & \textbf{14.5} & \textbf{23.6} & \textbf{37.4} & \textbf{49.3} & \textbf{64.0} & \textbf{88.2} \\
 & \gudhia & 10m+ & -- & -- & -- & -- & -- & -- & -- & -- & -- & -- & -- & -- \\
 & \gudhic & 21.4 & 10m+ & -- & -- & -- & -- & -- & -- & -- & -- & -- & -- & -- \\
 & \alphadual & 20.9 & 135.7 & 397.4 & 10m+ & -- & -- & -- & -- & -- & -- & -- & -- & -- \\
\midrule
\multirow{4}{*}{50} & \velocech & \textbf{0.14} & \textbf{0.55} & \textbf{1.28} & \textbf{2.26} & \textbf{3.68} & \textbf{5.07} & \textbf{9.38} & \textbf{17.1} & \textbf{27.3} & \textbf{43.0} & \textbf{56.0} & \textbf{73.0} & \textbf{99.1} \\
 & \gudhia & 10m+ & -- & -- & -- & -- & -- & -- & -- & -- & -- & -- & -- & -- \\
 & \gudhic & 27.4 & 10m+ & -- & -- & -- & -- & -- & -- & -- & -- & -- & -- & -- \\
 & \alphadual & 22.3 & 148.2 & 441.8 & 10m+ & -- & -- & -- & -- & -- & -- & -- & -- & -- \\
\midrule
\multirow{4}{*}{100} & \velocech & \textbf{0.19} & \textbf{0.74} & \textbf{1.68} & \textbf{2.95} & \textbf{4.83} & \textbf{6.87} & \textbf{12.7} & \textbf{21.7} & \textbf{34.3} & \textbf{51.8} & \textbf{66.9} & \textbf{86.4} & \textbf{116.4} \\
 & \gudhia & 10m+ & -- & -- & -- & -- & -- & -- & -- & -- & -- & -- & -- & -- \\
 & \gudhic & 37.9 & OOM & -- & -- & -- & -- & -- & -- & -- & -- & -- & -- & -- \\
 & \alphadual & 26.0 & 172.8 & 522.7 & 10m+ & -- & -- & -- & -- & -- & -- & -- & -- & -- \\
\bottomrule
\end{tabular}
\end{table}

\begin{table}[h]
\caption{Mean running time (s) over 5 random samples (noise 0.05) on the 19-sphere in dimensions 20, 50 and 100 (dim), for increasing numbers of points. Notation as in Table~\ref{tab:time-dspheres}. Best of each column in bold.}
\label{tab:time-19sphere}
\centering\setlength{\tabcolsep}{2pt}%
\def\resultsfs{\fontsize{10}{8.4}\selectfont}
\begin{tabular}{>{\resultsfs}c>{\resultsfs}l>{\resultsfs}r>{\resultsfs}r>{\resultsfs}r>{\resultsfs}r>{\resultsfs}r>{\resultsfs}r>{\resultsfs}r>{\resultsfs}r>{\resultsfs}r>{\resultsfs}r}
\toprule
\multicolumn{2}{>{\resultsfs}c}{ } & \multicolumn{10}{>{\resultsfs}c}{Number of points} \\
\cmidrule(l{3pt}r{3pt}){3-12}
dim & alg & 0.5K & 1K & 1.5K & 2K & 2.5K & 3K & 4K & 5K & 6K & 7K \\
\midrule
\multirow{4}{*}{20} & \velocech & \textbf{0.69} & \textbf{4.09} & \textbf{11.5} & \textbf{25.8} & \textbf{45.9} & \textbf{72.6} & \textbf{168.6} & \textbf{296.4} & \textbf{488.0} & 10m+ \\
 & \gudhia & 10m+ & -- & -- & -- & -- & -- & -- & -- & -- & -- \\
 & \gudhic & 22.0 & 10m+ & -- & -- & -- & -- & -- & -- & -- & -- \\
 & \alphadual & 268.8 & 10m+ & -- & -- & -- & -- & -- & -- & -- & -- \\
\midrule
\multirow{4}{*}{50} & \velocech & \textbf{1.09} & \textbf{6.17} & \textbf{17.5} & \textbf{38.4} & \textbf{66.5} & \textbf{106.9} & \textbf{239.2} & \textbf{425.5} & 10m+ & -- \\
 & \gudhia & 10m+ & -- & -- & -- & -- & -- & -- & -- & -- & -- \\
 & \gudhic & 28.6 & 10m+ & -- & -- & -- & -- & -- & -- & -- & -- \\
 & \alphadual & 270.6 & 10m+ & -- & -- & -- & -- & -- & -- & -- & -- \\
\midrule
\multirow{4}{*}{100} & \velocech & \textbf{1.71} & \textbf{10.1} & \textbf{28.8} & \textbf{61.3} & \textbf{102.6} & \textbf{168.1} & \textbf{383.1} & 10m+ & -- & -- \\
 & \gudhia & 10m+ & -- & -- & -- & -- & -- & -- & -- & -- & -- \\
 & \gudhic & 39.9 & OOM & -- & -- & -- & -- & -- & -- & -- & -- \\
 & \alphadual & 216.3 & 10m+ & -- & -- & -- & -- & -- & -- & -- & -- \\
\bottomrule
\end{tabular}
\end{table}

\begin{table}[h]
\caption{Mean running time (s) over 5 random samples (noise 0.05) on the 49-sphere in dimensions 50 and 100 (dim), for increasing numbers of points. Notation as in Table~\ref{tab:time-dspheres}. Best of each column in bold.}
\label{tab:time-49sphere}
\centering\setlength{\tabcolsep}{2pt}%
\def\resultsfs{\fontsize{10}{8.4}\selectfont}
\begin{tabular}{>{\resultsfs}c>{\resultsfs}l>{\resultsfs}r>{\resultsfs}r>{\resultsfs}r>{\resultsfs}r>{\resultsfs}r>{\resultsfs}r>{\resultsfs}r}
\toprule
\multicolumn{2}{>{\resultsfs}c}{ } & \multicolumn{7}{>{\resultsfs}c}{Number of points} \\
\cmidrule(l{3pt}r{3pt}){3-9}
dim & alg & 0.5K & 1K & 1.5K & 2K & 2.5K & 3K & 4K \\
\midrule
\multirow{4}{*}{50} & \velocech & \textbf{1.67} & \textbf{11.8} & \textbf{39.9} & \textbf{94.3} & \textbf{179.1} & \textbf{308.4} & 10m+ \\
 & \gudhia & 10m+ & -- & -- & -- & -- & -- & -- \\
 & \gudhic & 28.6 & 10m+ & -- & -- & -- & -- & -- \\
 & \alphadual & 95.4 & 10m+ & -- & -- & -- & -- & -- \\
\midrule
\multirow{4}{*}{100} & \velocech & \textbf{2.73} & \textbf{20.3} & \textbf{66.0} & \textbf{151.8} & \textbf{293.9} & \textbf{552.1} & 10m+ \\
 & \gudhia & 10m+ & -- & -- & -- & -- & -- & -- \\
 & \gudhic & 39.5 & OOM & -- & -- & -- & -- & -- \\
 & \alphadual & 90.5 & 10m+ & -- & -- & -- & -- & -- \\
\bottomrule
\end{tabular}
\end{table}

\begin{table}[ht]
\caption{Mean running time (s) over 5 random samples (noise 0.05) on the torus in dimension 3, 6, 9, 20, 50 and 100 (dim), for increasing numbers of points. Notation as in Table~\ref{tab:time-dspheres}. Best of each column in bold.}
\label{tab:time-torus}
\centering\setlength{\tabcolsep}{2pt}%
\def\resultsfs{\fontsize{9}{7.5}\selectfont}
\begin{tabular}{>{\resultsfs}c>{\resultsfs}l>{\resultsfs}r>{\resultsfs}r>{\resultsfs}r>{\resultsfs}r>{\resultsfs}r>{\resultsfs}r>{\resultsfs}r>{\resultsfs}r>{\resultsfs}r>{\resultsfs}r>{\resultsfs}r>{\resultsfs}r>{\resultsfs}r}
\toprule
\multicolumn{2}{>{\resultsfs}c}{ } & \multicolumn{13}{>{\resultsfs}c}{Number of points} \\
\cmidrule(l{3pt}r{3pt}){3-15}
dim & alg & 0.5K & 1K & 1.5K & 2K & 2.5K & 3K & 4K & 5K & 6K & 7K & 8K & 9K & 10K \\
\midrule
\multirow{4}{*}{3} & \velocech & \textbf{0.018} & 0.070 & 0.16 & 0.29 & 0.47 & 0.68 & 1.24 & 2.04 & 3.17 & 4.44 & 6.17 & 7.89 & 10.9 \\
 & \gudhia & 0.023 & \textbf{0.047} & \textbf{0.074} & \textbf{0.098} & \textbf{0.13} & \textbf{0.15} & \textbf{0.21} & \textbf{0.26} & \textbf{0.33} & \textbf{0.41} & \textbf{0.45} & \textbf{0.54} & \textbf{0.58} \\
 & \gudhic & 13.2 & 155.1 & 10m+ & -- & -- & -- & -- & -- & -- & -- & -- & -- & -- \\
 & \alphadual & 1.17 & 8.39 & 29.9 & 74.0 & 144.5 & 248.1 & 10m+$^\dagger$ & -- & -- & -- & -- & -- & -- \\
\midrule
\multirow{4}{*}{6} & \velocech & \textbf{0.018} & \textbf{0.068} & \textbf{0.16} & \textbf{0.31} & \textbf{0.50} & \textbf{0.76} & \textbf{1.44} & \textbf{2.23} & \textbf{3.45} & \textbf{4.92} & \textbf{6.74} & \textbf{9.08} & \textbf{11.0} \\
 & \gudhia & 256.0 & 10m+ & -- & -- & -- & -- & -- & -- & -- & -- & -- & -- & -- \\
 & \gudhic & 13.9 & 160.7 & OOM & -- & -- & -- & -- & -- & -- & -- & -- & -- & -- \\
 & \alphadual & 1.17 & 9.26 & 33.0 & 80.6 & 157.1 & 270.6 & 10m+ & -- & -- & -- & -- & -- & -- \\
\midrule
\multirow{4}{*}{9} & \velocech & \textbf{0.019} & \textbf{0.078} & \textbf{0.19} & \textbf{0.31} & \textbf{0.54} & \textbf{0.79} & \textbf{1.56} & \textbf{2.57} & \textbf{3.93} & \textbf{5.50} & \textbf{7.67} & \textbf{9.85} & \textbf{12.4} \\
 & \gudhia & 10m+ & -- & -- & -- & -- & -- & -- & -- & -- & -- & -- & -- & -- \\
 & \gudhic & 14.2 & 189.5 & OOM & -- & -- & -- & -- & -- & -- & -- & -- & -- & -- \\
 & \alphadual & 1.45 & 11.3 & 35.9 & 87.4 & 170.4 & 293.3 & 10m+ & -- & -- & -- & -- & -- & -- \\
\midrule
\multirow{4}{*}{20} & \velocech & \textbf{0.020} & \textbf{0.081} & \textbf{0.19} & \textbf{0.36} & \textbf{0.61} & \textbf{0.90} & \textbf{1.74} & \textbf{2.87} & \textbf{4.52} & \textbf{6.35} & \textbf{8.71} & \textbf{11.1} & \textbf{14.3} \\
 & \gudhia & 10m+ & -- & -- & -- & -- & -- & -- & -- & -- & -- & -- & -- & -- \\
 & \gudhic & 15.4 & 296.2 & OOM & -- & -- & -- & -- & -- & -- & -- & -- & -- & -- \\
 & \alphadual & 1.81 & 14.4 & 49.7 & 114.9 & 219.8 & 379.3 & 10m+ & -- & -- & -- & -- & -- & -- \\
\midrule
\multirow{4}{*}{50} & \velocech & \textbf{0.027} & \textbf{0.11} & \textbf{0.24} & \textbf{0.46} & \textbf{0.76} & \textbf{1.15} & \textbf{2.24} & \textbf{3.65} & \textbf{5.69} & \textbf{8.08} & \textbf{11.2} & \textbf{14.4} & \textbf{18.5} \\
 & \gudhia & 10m+ & -- & -- & -- & -- & -- & -- & -- & -- & -- & -- & -- & -- \\
 & \gudhic & 18.3 & 10m+ & -- & -- & -- & -- & -- & -- & -- & -- & -- & -- & -- \\
 & \alphadual & 2.95 & 23.5 & 79.6 & 182.1 & 355.1 & 10m+ & -- & -- & -- & -- & -- & -- & -- \\
\midrule
\multirow{4}{*}{100} & \velocech & \textbf{0.036} & \textbf{0.14} & \textbf{0.33} & \textbf{0.60} & \textbf{1.08} & \textbf{1.68} & \textbf{3.15} & \textbf{5.12} & \textbf{8.02} & \textbf{11.2} & \textbf{15.6} & \textbf{20.3} & \textbf{26.3} \\
 & \gudhia & 10m+ & -- & -- & -- & -- & -- & -- & -- & -- & -- & -- & -- & -- \\
 & \gudhic & 22.8 & 10m+ & -- & -- & -- & -- & -- & -- & -- & -- & -- & -- & -- \\
 & \alphadual & 4.95 & 39.6 & 126.7 & 301.9 & 591.8 & 10m+ & -- & -- & -- & -- & -- & -- & -- \\
\bottomrule
\end{tabular}
\end{table}

\begin{table}[h]
\caption{Mean peak memory (MB) over 5 random samples (noise 0.05) on the 2-sphere in dimensions 3, 6, 9, 20, 50 and 100 (dim), for increasing numbers of points. Notation as in Table~\ref{tab:mem-dspheres}. Lowest of each column in bold.}
\label{tab:mem-2sphere}
\centering\setlength{\tabcolsep}{2pt}%
\def\resultsfs{\fontsize{9}{7.5}\selectfont}
\begin{tabular}{>{\resultsfs}c>{\resultsfs}l>{\resultsfs}r>{\resultsfs}r>{\resultsfs}r>{\resultsfs}r>{\resultsfs}r>{\resultsfs}r>{\resultsfs}r>{\resultsfs}r>{\resultsfs}r>{\resultsfs}r>{\resultsfs}r>{\resultsfs}r>{\resultsfs}r}
\toprule
\multicolumn{2}{>{\resultsfs}c}{ } & \multicolumn{13}{>{\resultsfs}c}{Number of points} \\
\cmidrule(l{3pt}r{3pt}){3-15}
dim & alg & 0.5K & 1K & 1.5K & 2K & 2.5K & 3K & 4K & 5K & 6K & 7K & 8K & 9K & 10K \\
\midrule
\multirow{4}{*}{3} & \velocech & 5.0 & 14.2 & 29.0 & 49.9 & 76.8 & 109 & 192 & 300 & 438 & 593 & 769 & 961 & 1184 \\
 & \gudhia & \textbf{3.8} & \textbf{7.2} & \textbf{8.6} & \textbf{11.8} & \textbf{13.8} & \textbf{15.3} & \textbf{22.3} & \textbf{25.5} & \textbf{29.2} & \textbf{40.2} & \textbf{42.9} & \textbf{46.2} & \textbf{49.2} \\
 & \gudhic & 4017 & 31924 & OOM & -- & -- & -- & -- & -- & -- & -- & -- & -- & -- \\
 & \alphadual & 9.5 & 31.6 & 75.6 & 120 & 194 & 296 & 473 & 10m+ & -- & -- & -- & -- & -- \\
\midrule
\multirow{4}{*}{6} & \velocech & \textbf{5.0} & \textbf{14.2} & \textbf{29.0} & \textbf{50.0} & \textbf{77.0} & \textbf{109} & \textbf{192} & \textbf{300} & \textbf{439} & \textbf{594} & \textbf{770} & \textbf{962} & \textbf{1184} \\
 & \gudhia & 271 & 663 & 10m+ & -- & -- & -- & -- & -- & -- & -- & -- & -- & -- \\
 & \gudhic & 4339 & 34492 & OOM & -- & -- & -- & -- & -- & -- & -- & -- & -- & -- \\
 & \alphadual & 9.9 & 32.0 & 75.8 & 120 & 194 & 296 & 10m+ & -- & -- & -- & -- & -- & -- \\
\midrule
\multirow{4}{*}{9} & \velocech & \textbf{5.0} & \textbf{14.4} & \textbf{29.1} & \textbf{50.1} & \textbf{77.1} & \textbf{109} & \textbf{193} & \textbf{301} & \textbf{439} & \textbf{594} & \textbf{770} & \textbf{962} & \textbf{1185} \\
 & \gudhia & 10m+ & -- & -- & -- & -- & -- & -- & -- & -- & -- & -- & -- & -- \\
 & \gudhic & 4506 & 35827 & OOM & -- & -- & -- & -- & -- & -- & -- & -- & -- & -- \\
 & \alphadual & 9.3 & 32.1 & 76.0 & 121 & 194 & 297 & 10m+ & -- & -- & -- & -- & -- & -- \\
\midrule
\multirow{4}{*}{20} & \velocech & \textbf{5.1} & \textbf{14.4} & \textbf{29.3} & \textbf{50.5} & \textbf{77.5} & \textbf{110} & \textbf{193} & \textbf{301} & \textbf{440} & \textbf{595} & \textbf{772} & \textbf{964} & \textbf{1186} \\
 & \gudhia & 10m+ & -- & -- & -- & -- & -- & -- & -- & -- & -- & -- & -- & -- \\
 & \gudhic & 5473 & 43556 & OOM & -- & -- & -- & -- & -- & -- & -- & -- & -- & -- \\
 & \alphadual & 9.5 & 32.6 & 76.0 & 121 & 195 & 297 & 10m+ & -- & -- & -- & -- & -- & -- \\
\midrule
\multirow{4}{*}{50} & \velocech & \textbf{5.3} & \textbf{15.0} & \textbf{30.1} & \textbf{51.4} & \textbf{78.7} & \textbf{111} & \textbf{196} & \textbf{304} & \textbf{443} & \textbf{598} & \textbf{775} & \textbf{968} & \textbf{1191} \\
 & \gudhia & 10m+ & -- & -- & -- & -- & -- & -- & -- & -- & -- & -- & -- & -- \\
 & \gudhic & 7960 & 10m+ & -- & -- & -- & -- & -- & -- & -- & -- & -- & -- & -- \\
 & \alphadual & 9.6 & 32.4 & 76.5 & 121 & 194 & 10m+ & -- & -- & -- & -- & -- & -- & -- \\
\midrule
\multirow{4}{*}{100} & \velocech & \textbf{5.8} & \textbf{15.7} & \textbf{31.3} & \textbf{53.2} & \textbf{80.7} & \textbf{114} & \textbf{198} & \textbf{308} & \textbf{448} & \textbf{604} & \textbf{782} & \textbf{975} & \textbf{1199} \\
 & \gudhia & 10m+ & -- & -- & -- & -- & -- & -- & -- & -- & -- & -- & -- & -- \\
 & \gudhic & 12186 & 10m+ & -- & -- & -- & -- & -- & -- & -- & -- & -- & -- & -- \\
 & \alphadual & 9.8 & 33.1 & 78.3 & 124 & 10m+ & -- & -- & -- & -- & -- & -- & -- & -- \\
\bottomrule
\end{tabular}
\end{table}

\begin{table}[h]
\caption{Mean peak memory (MB) over 5 random samples (noise 0.05) on the 5-sphere in dimensions 6 and 9, for increasing numbers of points. Notation as in Table~\ref{tab:mem-dspheres}. Lowest of each column in bold.}
\label{tab:mem-5sphere}
\centering\setlength{\tabcolsep}{2pt}%
\def\resultsfs{\fontsize{9}{7.5}\selectfont}
\begin{tabular}{>{\resultsfs}c>{\resultsfs}l>{\resultsfs}r>{\resultsfs}r>{\resultsfs}r>{\resultsfs}r>{\resultsfs}r>{\resultsfs}r>{\resultsfs}r>{\resultsfs}r>{\resultsfs}r>{\resultsfs}r>{\resultsfs}r>{\resultsfs}r>{\resultsfs}r}
\toprule
\multicolumn{2}{>{\resultsfs}c}{ } & \multicolumn{13}{>{\resultsfs}c}{Number of points} \\
\cmidrule(l{3pt}r{3pt}){3-15}
dim & alg & 0.5K & 1K & 1.5K & 2K & 2.5K & 3K & 4K & 5K & 6K & 7K & 8K & 9K & 10K \\
\midrule
\multirow{4}{*}{6} & \velocech & \textbf{5.3} & \textbf{15.1} & \textbf{30.5} & \textbf{51.6} & \textbf{79.8} & \textbf{112} & \textbf{197} & \textbf{306} & \textbf{445} & \textbf{600} & \textbf{779} & \textbf{973} & \textbf{1196} \\
 & \gudhia & 374 & 1018 & 1586 & 2340 & 3071 & 4112 & 5422 & 6775 & 8973 & 10644 & 12247 & 13496 & 16854 \\
 & \gudhic & 5274 & 41976 & OOM & -- & -- & -- & -- & -- & -- & -- & -- & -- & -- \\
 & \alphadual & 35.2 & 79.9 & 150 & 193 & 317 & 399 & 10m+ & -- & -- & -- & -- & -- & -- \\
\midrule
\multirow{4}{*}{9} & \velocech & \textbf{5.4} & \textbf{15.1} & \textbf{30.6} & \textbf{51.7} & \textbf{79.9} & \textbf{112} & \textbf{197} & \textbf{306} & \textbf{445} & \textbf{600} & \textbf{779} & \textbf{973} & \textbf{1196} \\
 & \gudhia & 10m+ & -- & -- & -- & -- & -- & -- & -- & -- & -- & -- & -- & -- \\
 & \gudhic & 5547 & 10m+$^\dagger$ & -- & -- & -- & -- & -- & -- & -- & -- & -- & -- & -- \\
 & \alphadual & 35.3 & 80.0 & 150 & 192 & 317 & 400 & 10m+ & -- & -- & -- & -- & -- & -- \\
\bottomrule
\end{tabular}
\end{table}

\begin{table}[h]
\caption{Mean peak memory (MB) over 5 random samples (noise 0.05) on the 8-sphere in dimensions 9, 20, 50 and 100 (dim), for increasing numbers of points. Notation as in Table~\ref{tab:mem-dspheres}. Lowest of each column in bold.}
\label{tab:mem-8sphere}
\centering\setlength{\tabcolsep}{2pt}%
\def\resultsfs{\fontsize{10}{8.2}\selectfont}
\begin{tabular}{>{\resultsfs}c>{\resultsfs}l>{\resultsfs}r>{\resultsfs}r>{\resultsfs}r>{\resultsfs}r>{\resultsfs}r>{\resultsfs}r>{\resultsfs}r>{\resultsfs}r>{\resultsfs}r>{\resultsfs}r>{\resultsfs}r>{\resultsfs}r>{\resultsfs}r}
\toprule
\multicolumn{2}{>{\resultsfs}c}{ } & \multicolumn{13}{>{\resultsfs}c}{Number of points} \\
\cmidrule(l{3pt}r{3pt}){3-15}
dim & alg & 0.5K & 1K & 1.5K & 2K & 2.5K & 3K & 4K & 5K & 6K & 7K & 8K & 9K & 10K \\
\midrule
\multirow{4}{*}{9} & \velocech & \textbf{6.6} & \textbf{17.7} & \textbf{35.8} & \textbf{58.3} & \textbf{90.2} & \textbf{124} & \textbf{215} & \textbf{330} & \textbf{476} & \textbf{642} & \textbf{829} & \textbf{1029} & \textbf{1261} \\
 & \gudhia & 10m+ & -- & -- & -- & -- & -- & -- & -- & -- & -- & -- & -- & -- \\
 & \gudhic & 5722 & 10m+ & -- & -- & -- & -- & -- & -- & -- & -- & -- & -- & -- \\
 & \alphadual & 271 & 781 & 1554 & 10m+ & -- & -- & -- & -- & -- & -- & -- & -- & -- \\
\midrule
\multirow{4}{*}{20} & \velocech & \textbf{6.7} & \textbf{17.9} & \textbf{36.0} & \textbf{58.8} & \textbf{90.6} & \textbf{124} & \textbf{216} & \textbf{331} & \textbf{479} & \textbf{644} & \textbf{831} & \textbf{1031} & \textbf{1263} \\
 & \gudhia & 10m+ & -- & -- & -- & -- & -- & -- & -- & -- & -- & -- & -- & -- \\
 & \gudhic & 7509 & 10m+ & -- & -- & -- & -- & -- & -- & -- & -- & -- & -- & -- \\
 & \alphadual & 271 & 782 & 1553 & 10m+ & -- & -- & -- & -- & -- & -- & -- & -- & -- \\
\midrule
\multirow{4}{*}{50} & \velocech & \textbf{6.9} & \textbf{18.4} & \textbf{36.7} & \textbf{59.8} & \textbf{91.8} & \textbf{126} & \textbf{218} & \textbf{334} & \textbf{481} & \textbf{646} & \textbf{835} & \textbf{1035} & \textbf{1268} \\
 & \gudhia & 10m+ & -- & -- & -- & -- & -- & -- & -- & -- & -- & -- & -- & -- \\
 & \gudhic & 12103 & 10m+ & -- & -- & -- & -- & -- & -- & -- & -- & -- & -- & -- \\
 & \alphadual & 271 & 782 & 1553 & 10m+ & -- & -- & -- & -- & -- & -- & -- & -- & -- \\
\midrule
\multirow{4}{*}{100} & \velocech & \textbf{7.3} & \textbf{19.1} & \textbf{38.0} & \textbf{61.5} & \textbf{93.8} & \textbf{128} & \textbf{221} & \textbf{337} & \textbf{485} & \textbf{652} & \textbf{841} & \textbf{1042} & \textbf{1276} \\
 & \gudhia & 10m+ & -- & -- & -- & -- & -- & -- & -- & -- & -- & -- & -- & -- \\
 & \gudhic & 19904 & OOM & -- & -- & -- & -- & -- & -- & -- & -- & -- & -- & -- \\
 & \alphadual & 271 & 781 & 1556 & 10m+ & -- & -- & -- & -- & -- & -- & -- & -- & -- \\
\bottomrule
\end{tabular}
\end{table}

\begin{table}[h]
\caption{Mean peak memory (MB) over 5 random samples (noise 0.05) on the 19-sphere in dimensions 20, 50 and 100 (dim), for increasing numbers of points. Notation as in Table~\ref{tab:mem-dspheres}. Lowest of each column in bold.}
\label{tab:mem-19sphere}
\centering\setlength{\tabcolsep}{2pt}%
\def\resultsfs{\fontsize{10}{8.4}\selectfont}
\begin{tabular}{>{\resultsfs}c>{\resultsfs}l>{\resultsfs}r>{\resultsfs}r>{\resultsfs}r>{\resultsfs}r>{\resultsfs}r>{\resultsfs}r>{\resultsfs}r>{\resultsfs}r>{\resultsfs}r>{\resultsfs}r}
\toprule
\multicolumn{2}{>{\resultsfs}c}{ } & \multicolumn{10}{>{\resultsfs}c}{Number of points} \\
\cmidrule(l{3pt}r{3pt}){3-12}
dim & alg & 0.5K & 1K & 1.5K & 2K & 2.5K & 3K & 4K & 5K & 6K & 7K \\
\midrule
\multirow{4}{*}{20} & \velocech & \textbf{12.1} & \textbf{40.1} & \textbf{84.0} & \textbf{138} & \textbf{203} & \textbf{293} & \textbf{504} & \textbf{826} & \textbf{1104} & 10m+ \\
 & \gudhia & 10m+ & -- & -- & -- & -- & -- & -- & -- & -- & -- \\
 & \gudhic & 7756 & 10m+ & -- & -- & -- & -- & -- & -- & -- & -- \\
 & \alphadual & 2955 & 10m+ & -- & -- & -- & -- & -- & -- & -- & -- \\
\midrule
\multirow{4}{*}{50} & \velocech & \textbf{12.3} & \textbf{40.6} & \textbf{84.8} & \textbf{139} & \textbf{204} & \textbf{294} & \textbf{506} & \textbf{819} & 10m+ & -- \\
 & \gudhia & 10m+ & -- & -- & -- & -- & -- & -- & -- & -- & -- \\
 & \gudhic & 12690 & 10m+ & -- & -- & -- & -- & -- & -- & -- & -- \\
 & \alphadual & 2955 & 10m+ & -- & -- & -- & -- & -- & -- & -- & -- \\
\midrule
\multirow{4}{*}{100} & \velocech & \textbf{12.7} & \textbf{41.3} & \textbf{86.0} & \textbf{140} & \textbf{206} & \textbf{296} & \textbf{509} & 10m+ & -- & -- \\
 & \gudhia & 10m+ & -- & -- & -- & -- & -- & -- & -- & -- & -- \\
 & \gudhic & 21069 & OOM & -- & -- & -- & -- & -- & -- & -- & -- \\
 & \alphadual & 2955 & 10m+ & -- & -- & -- & -- & -- & -- & -- & -- \\
\bottomrule
\end{tabular}
\end{table}

\begin{table}[ht]
\caption{Mean peak memory (MB) over 5 random samples (noise 0.05) on the 49-sphere in dimensions 50 and 100 (dim), for increasing numbers of points. Notation as in Table~\ref{tab:mem-dspheres}. Lowest of each column in bold.}
\label{tab:mem-49sphere}
\centering\setlength{\tabcolsep}{2pt}%
\def\resultsfs{\fontsize{10}{8.4}\selectfont}
\begin{tabular}{>{\resultsfs}c>{\resultsfs}l>{\resultsfs}r>{\resultsfs}r>{\resultsfs}r>{\resultsfs}r>{\resultsfs}r>{\resultsfs}r>{\resultsfs}r}
\toprule
\multicolumn{2}{>{\resultsfs}c}{ } & \multicolumn{7}{>{\resultsfs}c}{Number of points} \\
\cmidrule(l{3pt}r{3pt}){3-9}
dim & alg & 0.5K & 1K & 1.5K & 2K & 2.5K & 3K & 4K \\
\midrule
\multirow{4}{*}{50} & \velocech & \textbf{12.6} & \textbf{45.2} & \textbf{107} & \textbf{177} & \textbf{261} & \textbf{424} & 10m+ \\
 & \gudhia & 10m+ & -- & -- & -- & -- & -- & -- \\
 & \gudhic & 12727 & 10m+ & -- & -- & -- & -- & -- \\
 & \alphadual & 2962 & 10m+ & -- & -- & -- & -- & -- \\
\midrule
\multirow{4}{*}{100} & \velocech & \textbf{13.0} & \textbf{45.8} & \textbf{109} & \textbf{179} & \textbf{262} & \textbf{427} & 10m+ \\
 & \gudhia & 10m+ & -- & -- & -- & -- & -- & -- \\
 & \gudhic & 21142 & OOM & -- & -- & -- & -- & -- \\
 & \alphadual & 2961 & 10m+ & -- & -- & -- & -- & -- \\
\bottomrule
\end{tabular}
\end{table}

\begin{table}[ht]
\caption{Mean peak memory (MB) over 5 random samples (noise 0.05) on the torus in dimensions 3, 6, 9, 20, 50 and 100 (dim), for increasing numbers of points. Notation as in Table~\ref{tab:time-dspheres}. Lowest of each column in bold.}
\label{tab:mem-torus}
\centering\setlength{\tabcolsep}{2pt}%
\def\resultsfs{\fontsize{9}{7.5}\selectfont}
\begin{tabular}{>{\resultsfs}c>{\resultsfs}l>{\resultsfs}r>{\resultsfs}r>{\resultsfs}r>{\resultsfs}r>{\resultsfs}r>{\resultsfs}r>{\resultsfs}r>{\resultsfs}r>{\resultsfs}r>{\resultsfs}r>{\resultsfs}r>{\resultsfs}r>{\resultsfs}r}
\toprule
\multicolumn{2}{>{\resultsfs}c}{ } & \multicolumn{13}{>{\resultsfs}c}{Number of points} \\
\cmidrule(l{3pt}r{3pt}){3-15}
dim & alg & 0.5K & 1K & 1.5K & 2K & 2.5K & 3K & 4K & 5K & 6K & 7K & 8K & 9K & 10K \\
\midrule
\multirow{4}{*}{3} & \velocech & 4.9 & 14.2 & 28.9 & 49.9 & 76.7 & 109 & 192 & 300 & 438 & 593 & 769 & 960 & 1183 \\
 & \gudhia & \textbf{4.0} & \textbf{7.2} & \textbf{8.4} & \textbf{12.1} & \textbf{13.6} & \textbf{15.2} & \textbf{22.1} & \textbf{24.9} & \textbf{28.9} & \textbf{39.7} & \textbf{42.4} & \textbf{45.3} & \textbf{48.4} \\
 & \gudhic & 3681 & 29229 & 10m+ & -- & -- & -- & -- & -- & -- & -- & -- & -- & -- \\
 & \alphadual & 9.5 & 32.0 & 76.0 & 120 & 194 & 296 & 10m+$^\dagger$ & -- & -- & -- & -- & -- & -- \\
\midrule
\multirow{4}{*}{6} & \velocech & \textbf{5.0} & \textbf{14.2} & \textbf{29.0} & \textbf{50.0} & \textbf{76.9} & \textbf{109} & \textbf{192} & \textbf{300} & \textbf{439} & \textbf{593} & \textbf{769} & \textbf{961} & \textbf{1184} \\
 & \gudhia & 374 & 10m+ & -- & -- & -- & -- & -- & -- & -- & -- & -- & -- & -- \\
 & \gudhic & 3928 & 31195 & OOM & -- & -- & -- & -- & -- & -- & -- & -- & -- & -- \\
 & \alphadual & 9.8 & 32.0 & 75.7 & 120 & 194 & 296 & 10m+ & -- & -- & -- & -- & -- & -- \\
\midrule
\multirow{4}{*}{9} & \velocech & \textbf{5.0} & \textbf{14.3} & \textbf{29.1} & \textbf{50.1} & \textbf{77.0} & \textbf{109} & \textbf{192} & \textbf{301} & \textbf{439} & \textbf{594} & \textbf{770} & \textbf{961} & \textbf{1184} \\
 & \gudhia & 10m+ & -- & -- & -- & -- & -- & -- & -- & -- & -- & -- & -- & -- \\
 & \gudhic & 4056 & 32216 & OOM & -- & -- & -- & -- & -- & -- & -- & -- & -- & -- \\
 & \alphadual & 9.6 & 32.1 & 76.0 & 121 & 194 & 296 & 10m+ & -- & -- & -- & -- & -- & -- \\
\midrule
\multirow{4}{*}{20} & \velocech & \textbf{5.1} & \textbf{14.4} & \textbf{29.4} & \textbf{50.4} & \textbf{77.4} & \textbf{110} & \textbf{193} & \textbf{301} & \textbf{440} & \textbf{595} & \textbf{771} & \textbf{963} & \textbf{1186} \\
 & \gudhia & 10m+ & -- & -- & -- & -- & -- & -- & -- & -- & -- & -- & -- & -- \\
 & \gudhic & 4798 & 38129 & OOM & -- & -- & -- & -- & -- & -- & -- & -- & -- & -- \\
 & \alphadual & 9.5 & 32.6 & 75.9 & 121 & 195 & 296 & 10m+ & -- & -- & -- & -- & -- & -- \\
\midrule
\multirow{4}{*}{50} & \velocech & \textbf{5.3} & \textbf{15.0} & \textbf{30.0} & \textbf{51.4} & \textbf{78.6} & \textbf{111} & \textbf{195} & \textbf{304} & \textbf{443} & \textbf{598} & \textbf{775} & \textbf{967} & \textbf{1191} \\
 & \gudhia & 10m+ & -- & -- & -- & -- & -- & -- & -- & -- & -- & -- & -- & -- \\
 & \gudhic & 6706 & 10m+ & -- & -- & -- & -- & -- & -- & -- & -- & -- & -- & -- \\
 & \alphadual & 9.7 & 32.5 & 76.6 & 121 & 194 & 10m+ & -- & -- & -- & -- & -- & -- & -- \\
\midrule
\multirow{4}{*}{100} & \velocech & \textbf{5.8} & \textbf{15.7} & \textbf{31.3} & \textbf{53.1} & \textbf{80.6} & \textbf{114} & \textbf{198} & \textbf{308} & \textbf{448} & \textbf{604} & \textbf{781} & \textbf{974} & \textbf{1198} \\
 & \gudhia & 10m+ & -- & -- & -- & -- & -- & -- & -- & -- & -- & -- & -- & -- \\
 & \gudhic & 9948 & 10m+ & -- & -- & -- & -- & -- & -- & -- & -- & -- & -- & -- \\
 & \alphadual & 10.1 & 32.8 & 78.8 & 124 & 198 & 10m+ & -- & -- & -- & -- & -- & -- & -- \\
\bottomrule
\end{tabular}
\end{table}

\end{document}